\documentclass[prl, showpacs, onecolumn]{revtex4-1}

\usepackage{epsfig}
\usepackage{color}

\usepackage{graphicx}

\makeatletter
\renewcommand{\c@secnumdepth}{0}
\makeatother

\usepackage{amssymb,amsfonts,amsmath}
\usepackage{multirow}

\usepackage{hyperref}

\DeclareMathOperator*{\argmin}{argmin}

\begin{document}

\title{Equation recovery for a simple soft glass system}

\author{Z. G. McBrearty$^1$, N. de Boeij$^2$, T. Muhren$^2$,  R. Benzi$^{3,4}$, F. Toschi$^2$, J. Trampert$^1$}

\address{$^{1}$Department of Earth Sciences, Utrecht University, Princetonlaan 8a, 3584 CB Utrecht, The Netherlands.\\
$^{2}$Department of Physics, Eindhoven University of Technology, PO Box 513, 5600  MB, Eindhoven, The Netherlands.\\
$^{3}$ Sino-Europe Complex Science Center, North University of China, Taiyuan 030051, China. \\
$^{4}$Department of Physics, University of ``Tor Vergata'', Via della Ricerca Scientifica 1, 00133 Rome, Italy.}


\begin{abstract}

    Soft glasses exhibit a rich variety of behaviours and, amongst others, can present dynamics under forcing which are similar to that of earthquakes.
    Currently there are many different ways to model these soft glasses, including a stochastic differential equation (SDE) which we are focussing on here.
    Using a slightly modified version of the Langevin regression framework, we show that we are able to recover SDEs for the relevant order parameter of soft glasses.
    We present results for cases of various levels of (imposed) stress, additive noise, and multiplicative noise in the system.
    In particular we show the strong forecasting power of the recovered equations, and relate this to risk forecasting in terms of probability densities for the size of the plastic events occurring in the soft glasses.
    We finally present results for the equation recovery for observables obtained from a Lattice Boltzmann simulation of a soft glass, where the underlying SDE is unknown.

\end{abstract}

\maketitle
\section{Introduction} \label{sec:introduction}
A soft glass, such as an emulsion  of two fluids, is an amorphous solid made from mesoscopic building blocks, which results in a rich dynamic of liquid and solid behaviours.
A review of different amorphous solids (of which soft glass is just one) can be found in \cite{nicolas_deformation_2018}.
The common traits of their dynamics \cite{berthier_yielding_2025} are that at small deformation they behave as an elastic solid, exhibiting a linear relation between stress and strain. 

Increasing the deformation of a material results in a progressively plastic behaviour, which is what we are interested in here. 
At even larger deformations, the material will yield.
This yielding is mostly material dependent and can manifest itself by shear-banding or failure in terms of shear localization and brittle failure.
Our interest in these soft glasses is motivated by their statistical behaviour. When soft glasses are sheared (e.g. by constant velocity walls in a Couette flow) close to yielding, plastic events or avalanches can emerge whose statistics are similar to those of earthquakes \cite{benzi_earthquake_2016}.

\begin{figure}[b]
    \centering
    \includegraphics[width=0.45\linewidth]{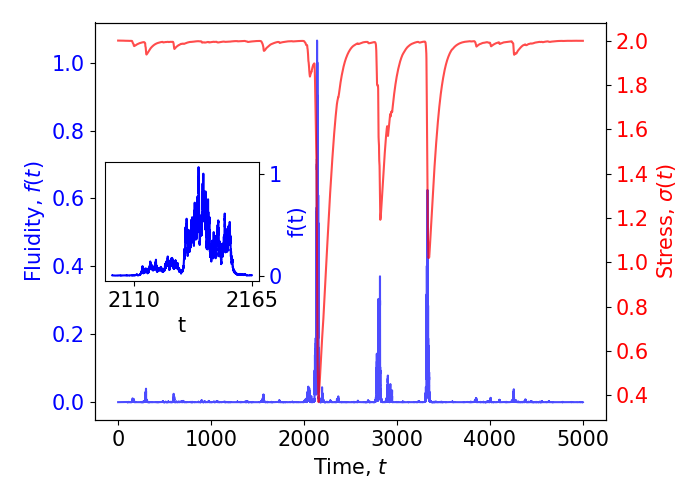}
    \includegraphics[width=0.45\linewidth]{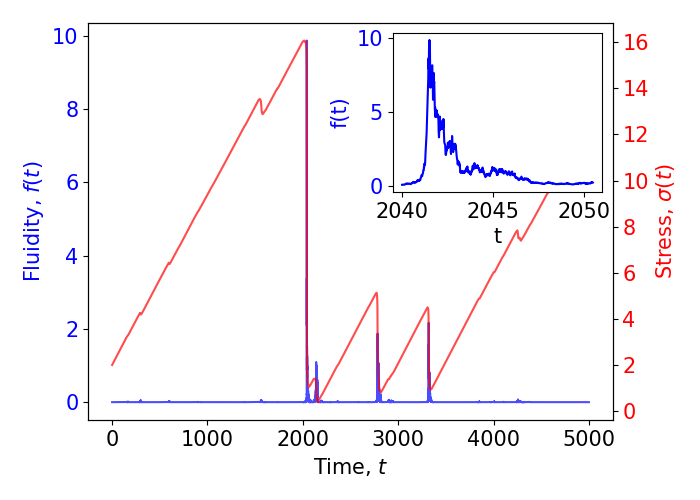}
    \caption{Left: Shear-banding effect on the fluidity-stress system.
        Right: Behaviour without shear-bands which allows stress to grow much larger.
        Insets: Zoom-in on the largest fluidity spikes in the respective datasets illustrates the avalanche-like behaviour of the plastic events.}
    \label{fig:Softglass}
\end{figure}

The stick-slip behaviour is associated with avalanches in a soft glass. 
The system builds up stress until a slip occurs, which releases that stress \cite{kumar_multi-component_2020}.
Depending on material properties, a soft glass can also show shear-banding, where flowing and non-flowing states co-exist. 
This limits the growth of stress within the system and restricts the maximum size of an avalanche \cite{benzi_continuum_2023}.
These two different behaviours of the same theoretical model are illustrated in the stress plot of Fig. \ref{fig:Softglass}.

Various approaches have been used to model soft glasses ranging from Molecular Dynamics \cite{ozawa_coarse-grained_2018, vasisht_residual_2022} to various mesoscopic models, such as the Soft Glass Rheology model \cite{moorcroft_age-dependent_2011}, the Shear Transformation Zone model \cite{manning_strain_2007} and the Lattice Boltzmann (LB) approach where two fluids on a grid interact according to known physical laws \cite{benzi_mesoscopic_2009, benzi_direct_2014, benzi_internal_2015, benzi_earthquake_2016, kumar_multi-component_2020, kumar_interevent_2020, kumar_direct_2023}.
Alternatively, a stochastic differential equation (SDE) can be used to describe the fluidity (which in steady-state is inverse viscosity) and stress of a system over time.
This fluidity model was originally proposed by various authors \cite{picard_simple_2002, picard_elastic_2004, bocquet_kinetic_2009} and later adapted by Benzi and colleagues \cite{benzi_cooperativity_2016, benzi_continuum_2021, benzi_continuum_2023} to describe a large spectrum of behaviours.
Fluidity acts as a local order parameter and is a proxy for the rate of plastic events occurring in the system.
Fluctuations in fluidity cause the stress drops (see Fig. \ref{fig:Softglass}).
The corresponding SDE describes the complex dynamics of the model and its coefficients inform us on the model properties.
Currently there is no direct link between the different modelling approaches in the sense that the parameters entering the LB model for instance cannot readily be translated into parameters required by the SDE to produce the same results.

Here we are interested in bridging the gap between the computer simulations and the theoretical SDE model by finding governing equations (the functional form of the SDE) using data from the various modelling approaches.
In a first step, we have to develop a method to recover the governing equations for the observables of soft glasses with their rich dynamics.
Therefore we need to start from an existing set of equations, integrate them and check under which conditions we can recover the original differential equations. This is the main purpose of this paper.
The technique can then be applied to systems without explicitly knowing the differential equations, such as LB, and hopefully earthquake data.
The ultimate purpose is to gain physical understanding of the system under investigation and be able to rapidly forecast (statistically or even deterministically) events.

Trying to discover the physical laws from observational data is as old as modern science itself. 
Throughout history most laws were discovered by physical intuition. 
Computational approaches to equation discovery from data are more recent and the first notable work was Symbolic Regression \cite{bongard_automated_2007, schmidt_distilling_2009}, where a predefined library of simple analytic expression is combined with a genetic algorithm to explain the data. 
The approach has seen many adjustments and an overview can be found in \cite{cranmer_interpretable_2023}. 
The family of SINDy methods \cite{brunton_discovering_2016} also requires a predefined library, but identifies the relevant terms using a sparsity promoting optimization.
The accuracy and interpretability of the discovered physics using SINDy outperforms many previous techniques.
As a result, SINDy has found many applications in various fields of science, such as biology \cite{prokop_biological_2024}, chemistry \cite{yang_atmospheric_2024}, physics and engineering \cite{brunton_discovering_2016, callaham_nonlinear_2021}.
Machine learning in terms of deep neural networks was also proposed, but the input-output relation is not easily interpretable in terms of physics.
A notable exception is PDE-net \cite{long_pde-net_2018}, which approximates differential operators by convolutions and recovers these operators using deep neural networks.

While most methods work relatively well on deterministic systems, many real world systems are noisy, either due to instrumental noise or natural agents, and are thus best described by SDEs.
Equation discovery for SDEs is considerably more challenging compared to its deterministic counterpart.
The most popular proposed methods to date are based on variations of SINDy. 
For Gaussian white noise, the pioneering method proposed to fit the first two Kramers-Moyal moments \cite{boninsegna_sparse_2018}.
An extension to coloured noise was the Langevin regression, where the fit to the probability density of the data was added as a pseudo-regularizer \cite{callaham_nonlinear_2021}.
Another variant is using a Bayesian approach combined with a spike and slab prior to fit the Kramers-Moyal moments \cite{tripura_sparse_2023}.
Another recent method uses the It\^o-Stratonovich correspondence to find drift and diffusion and generating noise directly from a single data trajectory \cite{ali_noise_2026}.
Koopman operator and generator theory has also recently been proposed to recover SDEs from data \cite{klus_data-driven_2020}. 
Here we explore variations on stochastic SINDy to identify which approach is most suitable for our soft glass system, which presents a richer dynamic than most systems used for benchmarking the different recovery methods.

In the following Method-section, we briefly describe the governing equations of a common stochastic system, and which observables they produce.
We will then introduce our SDE for soft glass and conclude the section by describing how various proposed methods of SINDy recover the SDE from the data.
In the Results-section, we evaluate the recovery method against increasingly complex behaviours of our soft glass model.
As an illustration, we present the recovery of an SDE for acceleration obtained by an LB simulation of a particular soft glass system.
Lastly we will discuss the results in a separate section before presenting concluding remarks.

\section{Method} \label{sec:method}
An It\^o SDE of a random variable $x$ is defined as
\begin{equation}
    dx = A(x)dt + B(x)d\beta(t) \label{eqn:ito}
\end{equation}
where $A(x)$ is the drift component, $B(x)$ is the diffusion component, and $d\beta(t) \sim N(0, dt)$ is a Wiener process distributed normally with $0$ mean and variance $dt$, where $dt$ is the sampling interval of the random variable.

By integrating this we get a single trajectory of the system from which we can extract statistics such as the Probability Density Function (PDF) and the Kramers-Moyal moments.
We can also directly evolve the PDF of the system over time using the Fokker-Planck equation,
\begin{equation} \label{eqn:fokker-planck}
    \frac{\partial P(t, x)}{\partial t} = -\frac{\partial}{\partial x}\left(A(x) P(t, x)\right) + \frac{\partial^2}{\partial x^2}\left(C(x) P(t, x)\right),
\end{equation}
where $C(x) = B^2(x)/2$.
The Fokker-Planck equation is difficult to solve in general, but if the PDF is stationary (i.e. independent of time) then eqn. \eqref{eqn:fokker-planck} reduces to the steady-state Fokker-Planck equation (SFP), much easier to solve numerically for given expressions for drift and diffusion.
In case of one variable the PDF has an analytical expression given by
\begin{equation} \label{eqn:sfp_soln_1var}
    P(x) = \frac{P_0}{C(x)}\exp\left(\int_{}^x\frac{A(x')}{C(x')}dx'\right)
\end{equation}
where $P_0$ is an appropriate normalisation factor depending on the chosen lower bound of the integral.
In systems with more variables, the SFP cannot in general be solved analytically and must be evaluated numerically.

The Kramers-Moyal finite-time moments of a PDF are defined \cite{risken_fokker-planck_1996} as 
\begin{align}
    m^{(n)}_{dt}(t, x) &= \frac{1}{n!}\mathbb{E}\left[\left(x' - x\right)^n\right] \nonumber \\
                    &= \frac{1}{n!}\int_{-\infty}^{\infty} (x' - x)^nP\left[t+{dt}, x' \vert t, x\right] dx',
                    \label{eqn:KM_moments_eqn}
\end{align}
where the ${dt}$ subscript is the difference in time between when $x$ and $x'$ are sampled and  $P[...]$ is the conditional PDF between times $t$ and $t+dt$.
The Kramers-Moyal moments of a PDF are then the limit ${dt} \to 0$.
For a time-independent SDE with an underlying Gaussian process, only the first and second moments are non-zero and are related to the drift and diffusion by
\begin{equation}
    A(x) = \lim_{{dt}\to0}\frac{m^{(1)}_{dt}(x)}{{dt}}
    \label{eqn:drift_from_moment}
\end{equation}
and
\begin{equation}
    C(x) = \frac{B(x)^2}{2} = \lim_{{dt}\to0}\frac{m^{(2)}_{dt}(x)}{{dt}}
    \label{eqn:diffusion_from_moment}
\end{equation}
respectively.
In practice these moments are approximated by finite sums over the available dataset, thus the drift and diffusion are given by,
\begin{align}
    A(x_j) &= \frac{1}{N_j dt} \sum_{x_i \in B_j} K[\left(x_{i+1} - x_i\right)], \\
    C(x_j) &= \frac{1}{2N_j dt} \sum_{x_i \in B_j} K[\left(x_{i+1} - x_i\right)^2],
\end{align}
where $B_j$ is the $j$th bin with centre $x_j$ and $N_j$ is the number of $x$ values in the $j$th bin, and $K$ is a Gaussian kernel tuned to the dataset.
In order to calculate the PDF and moments we use a kernel-based estimation implemented in Python \cite{gorjao_kramersmoyal_2019} instead of the histogram approach used in the original Langevin regression \cite{callaham_nonlinear_2021}.
This helps to reduce the amount of data required for the convergence of the PDF and moments.
Since we have a non-zero time-step $dt$, there are some small finite time effects of order $dt$ in the moments \cite{callaham_nonlinear_2021} which are small due to our choice of $dt=10^{-3}$ (see Appendix \ref{app:finite_time} for details).

For our soft glass model a space averaged or 0D (space averaged) SDE for the field $\phi$, where $\phi^2=f$ represents the fluidity, can be derived as \cite{benzi_cooperativity_2016, muhren_avalanche_2026}
\begin{equation} \label{eqn:softglass_fluidity}
    d\phi = \left(-R\phi +m\left(\sigma\right)\phi^3 - \phi^3\vert\phi\vert\right)dt + \sqrt{\epsilon_0 + \epsilon_1\phi^2} d\beta(t),
\end{equation}
where $R$ is a small relaxation constant, which governs the time the system takes to return to its equilibrium position if it is perturbed. $\epsilon_0$ is a measure of mechanical noise. In the absence of system forcing $R$ and $\epsilon_0$ can be combined to give the baseline fluidity $f_0 = \epsilon_0 / 2R$. $\epsilon_1$ is the inverse of the time required for some correlation to build up in the spatial system, in this case giving a timescale for large events to occur. $m(\sigma) = (\sigma - 1) / \sqrt{\sigma}\ \Theta(\sigma - 1)$ is the bulk fluidity within the flowing region or shear-band ($\Theta$ is the Heaviside function), and $d\beta(t)$ is a random number drawn from a normal distribution with zero mean and variance $dt$ describing a Wiener process.
The absolute term in the equation is the result of transforming from an always positive fluidity $f$ to $\phi = \sqrt{f}$ as this allows for easier mathematical manipulation and numerical simulation \cite{benzi_cooperativity_2016}.

In order to model a simple shear setup this equation is coupled with a Maxwell equation (an ODE) for the shear stress $\sigma$ given by
\begin{equation} \label{eqn:softglass_stress}
    \dot \sigma = \frac{1}{\tau}\left(U - \phi^2\sigma + l_b\left[\phi^2 - m^2\left(\sigma\right)\right]\sigma\right),
\end{equation}
where $\tau$ is the separation of timescales between stress and fluidity, $U$ the shear strain rate due to the velocity difference between top and bottom walls across a distance $L=1$, and $l_b$ is the size of a shear-band in the system. 

Of particular note is that higher values of $\epsilon_0$ lead to more frequent periods of high fluidity (interpreted as avalanches of plastic events), meaning that the higher order terms in equation (\ref{eqn:softglass_fluidity}) are active more frequently.
$R$ controls how much the stress can grow before an avalanche occurs, thus reducing the baseline fluidity.
The timescale for a spatial correlation to build up in the system, and thus the minimum time for a large avalanche to occur, is given by $\epsilon_1^{-1}$.
The derivation of the 0D model \cite{muhren_avalanche_2026} imposes a restriction on the values of $R$ and $\epsilon_1$.
In order for the spatial averaging to be a valid description of the system, the value of $\delta = R / \epsilon_1 \le 1/2$.
In this regime the entire system is correlated in the timescale given by $\epsilon_1^{-1}$.
If $\delta  > 1/2$ then only a limited part of the system is correlated in this timescale and the full space dependent equations must be used to describe the dynamics.
In this paper we solely focus on the 0D model with its simpler dynamics, and will investigate the recovery of the spacially dependent model in future work.

In a first instance we also keep the stress constant (i.e. $\dot \sigma = 0$ in eqn. (\ref{eqn:softglass_stress})), meaning that $m(\sigma)$ is constant and eqn. (\ref{eqn:softglass_fluidity}) then corresponds to a simple Langevin as in eqn. (\ref{eqn:ito}).

To continue our analysis we use a symbolic method based on the family of SINDy methods.
The SINDy method developed by Brunton et. al. \cite{brunton_discovering_2016} was initially used to find the equation for an ordinary differential equation from a dataset.
This method supposes that an ODE $\dot x$ can be modelled by some linear combination of non-linear functions in a pre-defined library $L(x)$ arranged in the form of a vector (see below how we define our libraries for drift and diffusion),
$$
    \dot x = L^T(x) \xi
$$
where $^T$ stands for transpose.
This equation is then solved for the coefficients $\xi$ with Sequentially Thresholded Least Squares (STLSQ) with some sparsity promoting term which, using some threshold, sets coefficients to $0$ for non-essential library terms.
This method is somewhat robust to noisy data, especially with extensions such as Ensemble SINDy \cite{fasel_ensemble-sindy_2022}, which means that SDEs which only have small additive noise can also be identified.
Ensemble SINDy involves training multiple SINDy models on different datasets or different sets of library functions formed by bootstrapping, and then taking an average of the output models.
The individual SINDy models can be used to find a probability that a term should be included in the final model, as well as an uncertainty estimate in the coefficients of the final model.

While the SINDy method was originally developed for ordinary differential equations, the principle of sparsely fitting an arbitrary library of functions to a dataset is very general.
Thus, Boninsegna et. al. \cite{boninsegna_sparse_2018} applied SINDy to the case of an SDE where they fitted the first and second Kramers-Moyal moments of a dataset (see eqn. \eqref{eqn:KM_moments_eqn} or \cite{risken_fokker-planck_1996}) to the drift and diffusion terms of the SDE respectively.
Boninsegna et al. also made a switch from STLSQ to Stepwise Sparse Regression (SSR) which allowed them to tune the desired level of sparsity and to identify which terms in the library meaningfully contribute to fitting the moments.
This means that coefficients corresponding to terms which are small but have large importance in the fitting will be kept, which is not a guarantee when using STLSQ.
This method was applied to a double well with a constant diffusion term, as well as a projected dynamics, where the state was observed indirectly by secondary observables.
For both cases this stochastic version of SINDy worked very well.

Langevin Regression (LR) from Callaham et. al. \cite{callaham_nonlinear_2021} was an extension to the Boninsegna et al. method which aimed to be able to identify Langevin dynamics  (i.e. eqn. \eqref{eqn:ito}) from data corresponding to general nonlinear dynamics, which either are purely deterministic systems with unresolved dynamics or correspond to noisy systems.
They ensured statistical consistency between the recovered models and the observed system using the steady-state Fokker-Planck (SFP) equation (see eqn. \eqref{eqn:fokker-planck} or \cite{risken_fokker-planck_1996}).
Once a guess is made for the first two Kramers-Moyal moments, and assuming a stationary process, the SFP equation can be solved for the corresponding PDF and compared to the data PDF using the Kullbach-Leibler divergence.
Statistically consistent models can thus be found by minimising this divergence (along with the squared difference of the moments) with respect to the model coefficients.

This ability of LR to find an SDE approximating both resolved and unresolved dynamics sounds ideal to test how well this method works to recover our 0D SDE (eqn.(\ref{eqn:softglass_fluidity}) with constant stress).

In LR the drift and diffusion terms were estimated at the same time by performing a least-squares minimisation of the moments with a Kullback-Leibler divergence of the corresponding probability distribution as a (pseudo-) regularisation term.
In our work we found advantages separating drift and diffusion into separate (independent) cost functions given by
\begin{equation} \label{eqn:split_SFP_L1_minimisation}
    H_Q(\xi_Q) = \alpha \frac{\| Q(x) - \hat Q(\xi_Q)(x)\|_1}{\| Q(x)\|_1} + (1-\alpha) D_{\text{J}}(P(x), \hat{P}_Q(\xi_Q)(x))
\end{equation}
where $\hat Q (\xi_Q)(x) = L_{Q}^T(x)\xi_Q$ denotes a quantity estimated via a non-linear library with label $Q = A$ and $Q = C$ for drift and diffusion respectively.
A mixing term between the data-fidelity term and PDF divergence is $\alpha \in [0, 1]$, and the estimated probability $\hat{P}_Q$ is given by
\begin{equation}
    \hat{P}_A(x) = \text{SFP}(L^T_A(x)\xi_A, C(x))
\end{equation}
and
\begin{equation}
    \hat{P}_C(x) = \text{SFP}(A(x), L_C^T(x)\xi_C)
\end{equation}
where `SFP' is short-hand for solving eqn. \eqref{eqn:fokker-planck} for the steady-state PDF numerically or analytically using either drift or diffusion from the data.
For each regression the library terms $L^T_{Q}(x)$ can be different, and $\xi_Q$ are the (sparse) coefficient vectors for those libraries.
To compare the PDFs we use the Jeffrey's Divergence,
\begin{equation}
    D_\text{J}\left(P_1(x), P_2(x)\right) = \int_{-\infty}^{+\infty}\left(P_1(x) - P_2(x)\right)\log\left(\frac{P_1(x)}{P_2(x)}\right)dx,
\end{equation}
which is the symmetric form of the KL divergence as this slightly improves the stability of the regression.
Additionally an $L_1$ norm is used for the moment fitting instead of an $L_2$ norm to reduce the influence of outliers on the regression.

Due to the non-differentiability of the $L_1$ norm and Jeffrey's Divergence, we use the implementation of Powell's method from the Scipy Python package in order to perform the minimisations.
Powell's method handles non-differentiable functions well.
Nelder-Mead would be an alternative, but we found that it struggles due to the difference in magnitude of many of the parameters of the model.

By separating the regressions for drift and diffusion terms, we reduce the problem of one moment being more informative than the other resulting in a reduced trade-off between the symbolic expressions of the moments.

The coefficients for the drift and diffusion are then recovered as,
\begin{align}
    \hat{\xi}_{A} &= \argmin_{\xi_A} H_A(\xi_A), \\
    \hat{\xi}_{C} &= \argmin_{\xi_C} H_C(\xi_C).
\end{align}
Sparsity in the coefficients can then be enforced with the SSR method proposed in Stochastic SINDy \cite{boninsegna_sparse_2018}.
In our case we use the largest model error as a criterium for eliminating a term from the model space.

The selection of library functions for the drift and diffusion are influenced by the physics of the system.
Since the physically real quantity from our system is $f = \phi^2$, we can impose a symmetry on the drift such that the transformation $\phi \to -\phi$ is invariant, thus all the terms must be odd.
Additionally for the diffusion we expect that the magnitude of the noise should be the same for both $\phi$ and $-\phi$, thus all the terms must be even.
Both of these choices are also supported by a visual inspection of the drift and diffusion data, i.e. the first and second Kramers-Moyal moment, respectively.

The library for the drift, $L^T_A(x)$, is thus constructed from odd polynomials of $x$ and odd polynomials of $x$ multiplied by $|x|$,
$$
    L_{A}^T(x) = \left[x,\ x\left|x\right|,\ x^3,\ x^3\left|x\right|,\ x^5\right],
$$
since we know that our target drift is an odd function.
The library for the diffusion, $L^T_C(x)$, is constructed from even powers of $x$ up to 6,
$$
    L_{C}^T(x) = \left[1,\ x^2,\ x^4,\ x^6\right]
$$
since we know that our target diffusion is an even function.
These libraries are sufficiently big for describing the system without having too many high-order terms which would over-fit to noise in the datasets.

Additionally, we wish to estimate the errors in the Kramers-Moyal moments and the models estimated from those data.
To do this a bootstrapping procedure, similar in principle to Ensemble-SINDy \cite{fasel_ensemble-sindy_2022}, is used.
In this procedure the integrated trajectory is resampled with replacement to create $K$ different Kramers-Moyal datasets indexed by $k$.
A SINDy model is then regressed on each of these bootstraps and the average of and standard deviation of the coefficient vector is reported here.

\begin{figure}[h!]
    \centering
    \includegraphics[width=0.7\linewidth]{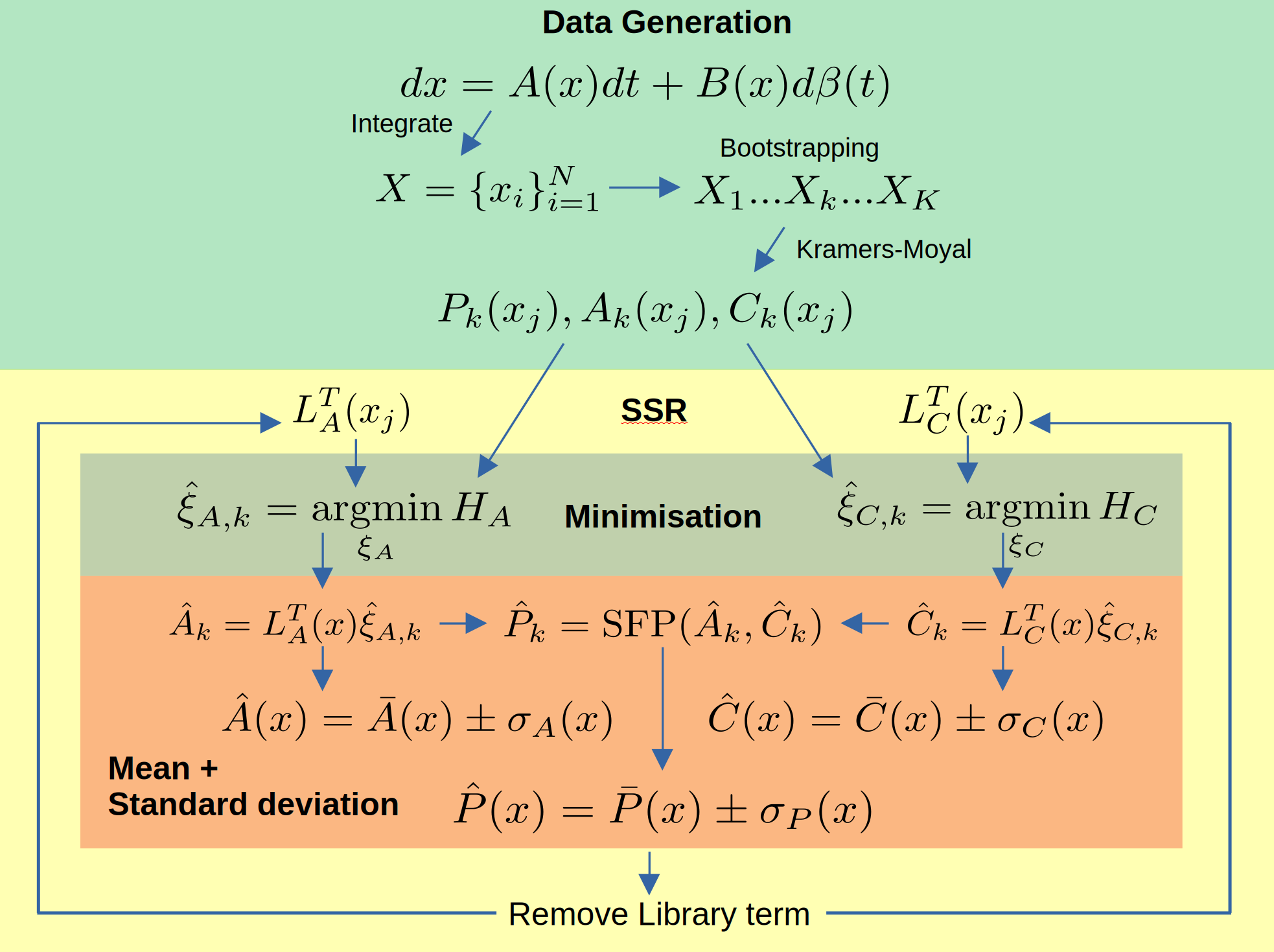}
    \caption{Summary of the processing for the method used, referencing equations given in the text and resulting in the mean and standard deviation for the estimation of the drift, diffusion, and PDFs.
    Here the number of time-steps integrated is $N$ where each time step is indexed by $i$, the number of bootstraps $K$ indexed by $k$, and the KDE evaluation points $x_j$.
    The final step (Mean + Standard deviation) can be performed either on the symbolic equations ($x$) or on evaluated data points ($x_j$).
    The SSR loop is run until a desired sparsity in the drift and diffusion is reached.}
    \label{fig:method_summary}
\end{figure}

A summary of the method is given in Fig. \ref{fig:method_summary} showing first the data generation, the minimisations, then statistical processing of the bootstrapping.

\section{Results} \label{sec:results}

\begin{figure}
    \centering
    \includegraphics[width=0.40\linewidth]{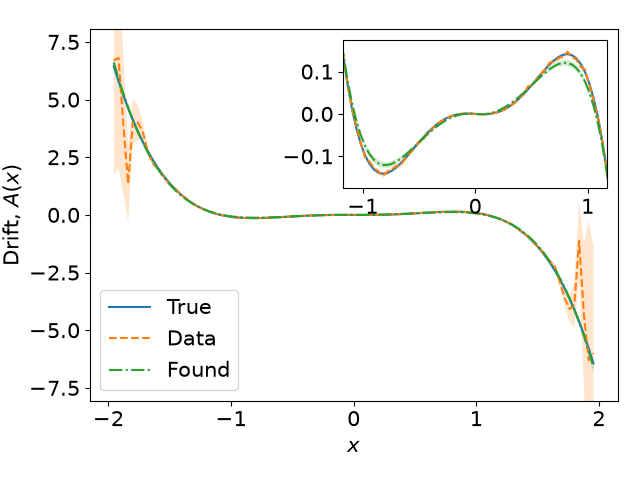}
    \includegraphics[width=0.40\linewidth]{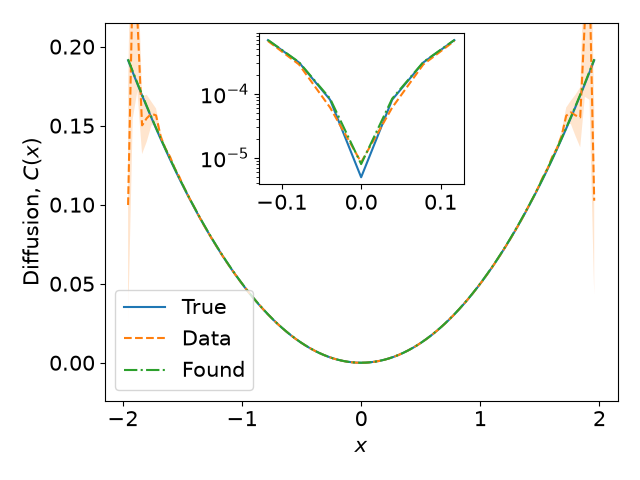}
    \includegraphics[width=0.40\linewidth]{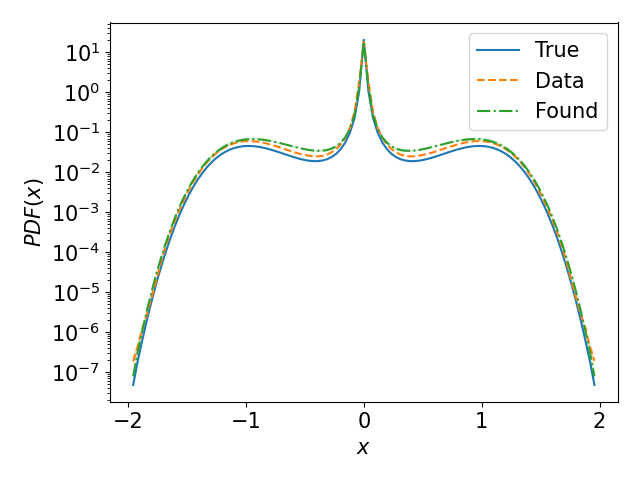}
    \includegraphics[width=0.40\linewidth]{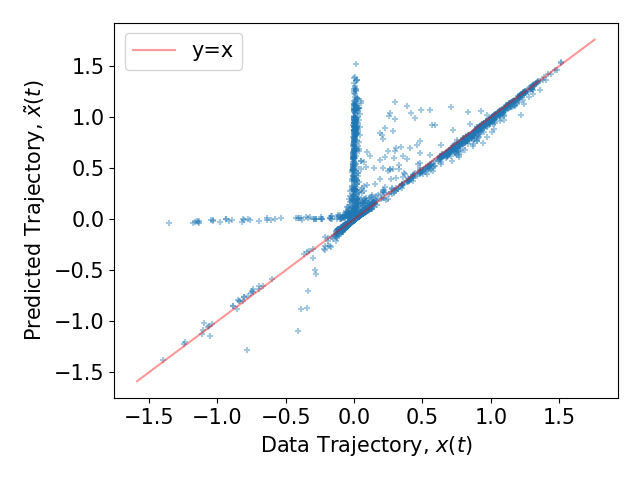}
    \caption{
        Recovery of eqn. \eqref{eqn:softglass_const_stress} with reference values given in the text.
        The top two panels show the true (blue solid), data (orange dashed) and recovered (green dot-dashed) Kramers-Moyal moments for the drift (left) and diffusion (right).
        Inset in the top left drift panel is a zoomed in view for $-1 < x < 1$.
        Inset in the top right diffusion panel is a zoomed in view for $-0.1 < x < 0.1$ to show $\epsilon_0$.
        In the bottom left the PDFs are shown in the same colour format.
        Shaded orange and green regions on the moments and PDFs show errors given by bootstrapping.
        In the bottom right a scatter plot of a trajectory for the found equation is plotted against the true equation, where the line $y=x$ indicates that the two trajectories coincide.
        The $R^2$-value for the prediction against true trajectory is $R^2=0.57$.
    }
    \label{fig:investigate_default}
\end{figure}

In a first step to recover the fully coupled soft glass system, eqns. \eqref{eqn:softglass_fluidity} and \eqref{eqn:softglass_stress}, we consider the case of constant stress,
\begin{equation} \label{eqn:softglass_const_stress}
    dx = (-Rx + m(\sigma)x^3 - x^3|x|)dt + \sqrt{\epsilon_0 + \epsilon_1x^2}d\beta(t),
\end{equation}
with reference parameters of $R = 0.016$, $\sigma = 2.86$ i.e. $m(\sigma) = 1.1$, $\epsilon_0 = 10^{-5}$, and $\epsilon_1 = 0.1$.
The efficacy of the recovery is then evaluated for different values of the stress (i.e. $m(\sigma)$), additive noise ($\epsilon_0$), and multiplicative noise ($\epsilon_1$).
Since $R$ and $\epsilon_1$ are dynamically linked by $\delta = R / \epsilon_1$ we do not vary $R$.
For each recovery we generate a single trajectory of $N=10^9$ time-steps with a time-step of $dt=10^{-3}$, and then make $50$ subsamples with replacement of the same size as a bootstrap for error analysis.
The Kramers-Moyal moments are then generated from each of these bootstraps with $101$ evenly spaced evaluation points.

The recovery for the reference values of the system is shown in Fig. \ref{fig:investigate_default}.
The first moment (drift) is shown in the top left panel.
The true drift is shown as a blue solid line, Kramers-Moyal (KM) drift estimation from the data as an orange dashed line, and the equation fitted to the KM drift by our method as a green dot-dash line.
A zoomed in view of the data between $-1 < x < 1$ is shown in the inset in order to highlight the fit.
The second moment (diffusion) is plotted in the top right and the PDF is plotted in the bottom left, both with the same colour scheme as for the drift.
The jitter around high absolute values of $x$ in the estimated KM moments points out a general problem for systems where extreme values are rarely visited by the dynamics
The PDFs are a numerical solution to the stationary eqn. \eqref{eqn:fokker-planck} implemented by Callaham et al \cite{callaham_nonlinear_2021}.
The use of the $L_1$ norm in the cost functions (see eqn. \eqref{eqn:split_SFP_L1_minimisation}) means the outliers in the first and second moments at $|x| > 1.5$ do not have a strong influence in the regression.

In the bottom right panel two trajectories are compared.
One trajectory is integrated with the true equations, and the other is predicted with the recovered equations.
Both trajectories are integrated with an Euler-Maruyama scheme and have the same set of random numbers at each time-step.
For most of the parameter sets we compare trajectories of $10^7$ time-steps.
Since the moments are correctly identified the trajectories are in very good agreement as shown by most of the points lying on the $y=x$ line.
Sets of horizontal or vertical datapoints indicate times where there was an avalanche in the data trajectory but not in the predicted trajectory, or vice-versa.
However these deviations between the trajectories are quickly rectified because the system has a strong tendency to reset to $x=0$.
We can see in the scatter plot that in general the recovered equation slightly overestimates the magnitude of the trajectory, which is also reflected in the PDFs.

We use the $R^2$-score to evaluate how different the predicted trajectory is compared to the true trajectory.
The ideal case of $R^2=1$ indicates that the predicted trajectory is exactly the same as the true trajectory.
In some cases the prediction is different to the true trajectory only by some scaling factor, in that case we also report a `scaled' $R^2$-score given as the correlation between a scaled prediction and true trajectory.
In the reference case the $R^2$-score was $R^2=0.57$.

The exact equations recovered for this reference system, and all following systems, are given in Appendix \ref{app:recovered_equations}, along with confidence intervals for the coefficients and plots of the trajectories as time-series.

\subsection{Different additive noise levels} \label{sub:additive}

\begin{figure}
    \centering
    \includegraphics[width=0.40\linewidth]{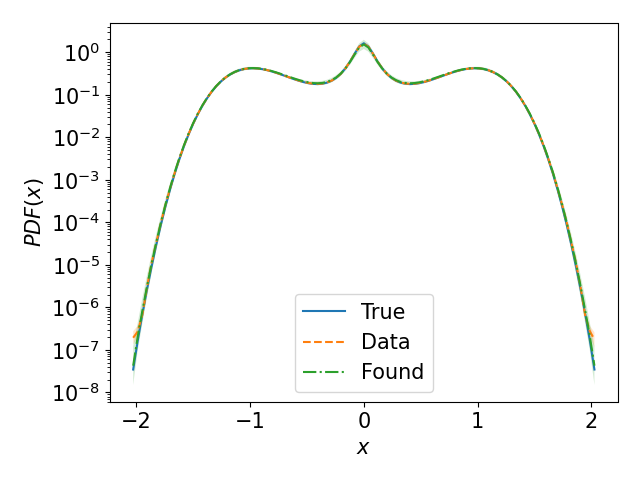}
    \includegraphics[width=0.40\linewidth]{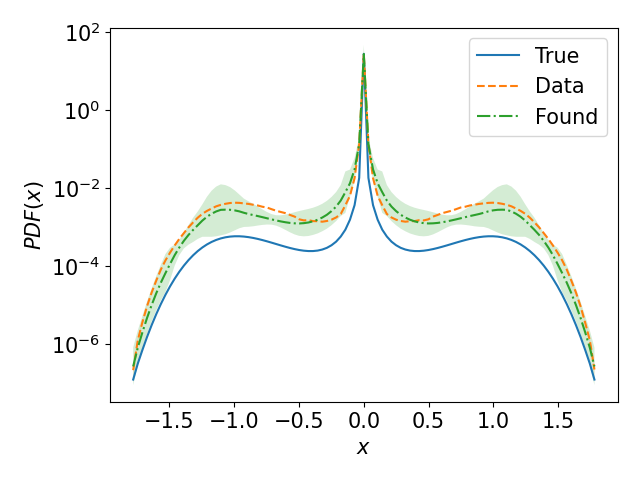}
    \includegraphics[width=0.40\linewidth]{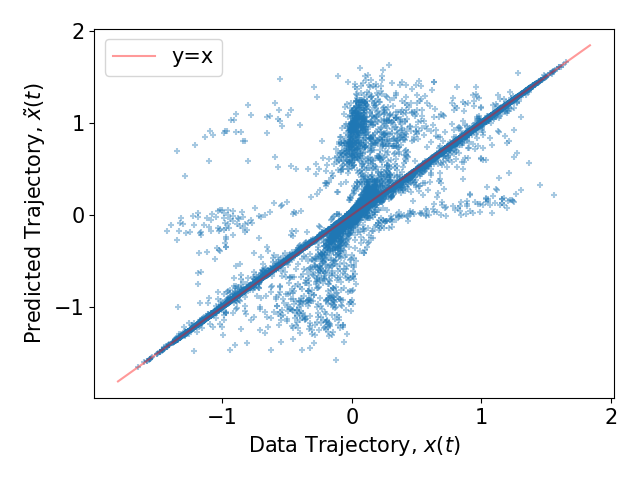}
    \includegraphics[width=0.40\linewidth]{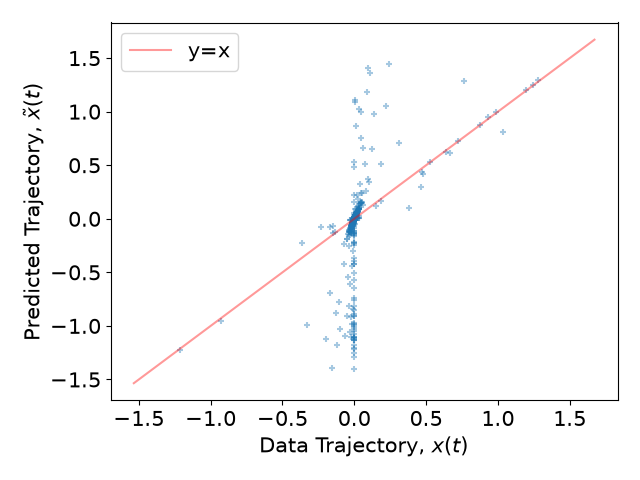}
    \caption{Left: The PDF (top) and predicted trajectory (bottom) for a high additive noise of $\epsilon_0 = 10^{-3}$.
    Right: The same as the left but for a low additive noise of $\epsilon_0 = 10^{-7}$.
    Coloured shaded regions indicate errors calculated by bootstrapping.
    Despite the differences between the tails of the True and Data PDFs in the low noise system, the data is stationary and the difference appears due to rounding (see discussion for more details).}
    \label{fig:investigate_noise}
\end{figure}

In the absence of any forcing $U$, the system nevertheless shows fluctuations. See Benzi et al. \cite{benzi_cooperativity_2016} for a detailed analysis.
Base fluidity $f_0$ is the average rate of plastic events in a system with no forcing and is related to the additive noise $\epsilon_0$ and the relaxation constant $R$ as
$$
f_0 = \langle\phi^2\rangle = \frac{\epsilon_0}{2R}.
$$

The expectation is that a system with lower base fluidity (thus lower $\epsilon_0$) would have fewer periods of high fluidity and thus would be more difficult to recover since the data is much sparser, and vice-versa.
To test this hypothesis, additive noise levels of $\epsilon_0 = 10^{-3}$ and $10^{-7}$ are chosen as high and low activity respectively, while the reference noise level of $\epsilon_0=10^{-5}$ being considered a case of medium activity.

Fig. \ref{fig:investigate_noise} shows the PDFs and trajectories derived from the found equations for the higher noise (left) and lower noise (right).
The higher noise is very information dense and so the dynamics are almost perfectly captured. 
The $R^2$-score for the $\tilde x=x$ fit for the high additive noise predicted vs data trajectory was $R^2=0.81$.
The predictability is higher than for the reference system, but still misses events.
The prediction overestimates and also underestimates the true trajectory.
This is most likely due to small differences between the integrations building up over time instead of failing to predict.

The lower noise shows more significant deviations in both, the PDFs and the projected trajectories.
In this particular case $\epsilon_0$ was estimated as $(7\pm3) \times 10^{-7}$; $7$ times larger than the true value of $1\times10^{-7}$ with a significant error margin which does not capture the true value.
The result of this is that the recovered system has a bias towards larger values than the true system, as shown in the predicted trajectory where the predicted fluidity coincides with the true but is consistently over-estimated.
Details for why this overestimate occurs are given in the discussion.
The raw $R^2$-score for the low additive noise case is very low ($R^2=-3$), however scaling the predicted trajectory (to $y=0.29\tilde x$) gives a scaled $R^2$-score of $R^2=0.24$.
This low score is mostly due to over-predicting the frequency of large events.
The majority of the data lies in the range $|x| < 0.05$.
By only including data in this range, i.e. removing the large events, the prediction scores a scaled $R^2=0.99$.

\subsection{Different stress levels} \label{sub:stress}

\begin{figure}
    \centering
    \includegraphics[width=0.32\linewidth]{default/moment1_true_kmcerr_founderr_inset.png}
    \includegraphics[width=0.32\linewidth]{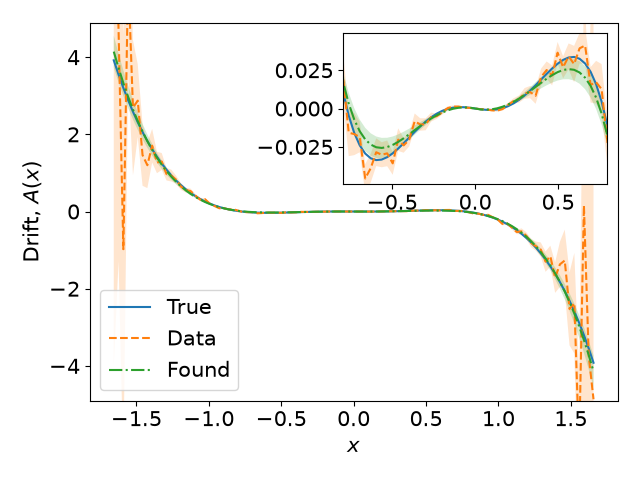}
    \includegraphics[width=0.32\linewidth]{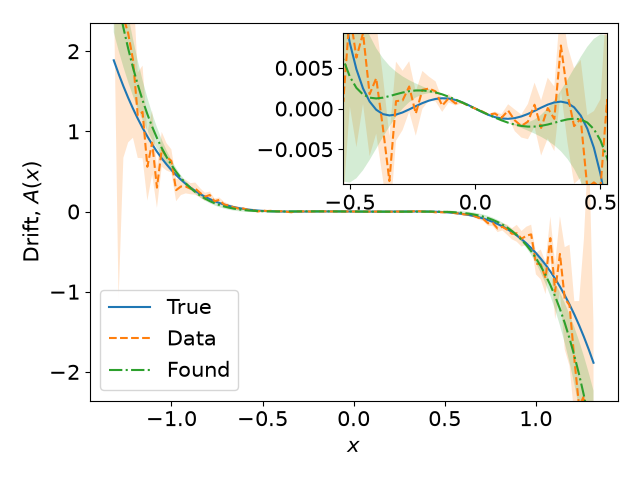}
    \caption{The true (blue), Kramers-Moyal estimation from data (orange), and equation recovered with our method (green) for the drift component of eqn. \eqref{eqn:softglass_const_stress} is shown for, from left to right, $m(\sigma)= 1.1,\ 0.8,$ and $0.5$.
    Inset in each figure is an expanded view of the middle of the dataset where the different values of $m(\sigma)$ have a large effect on the shape.}
    \label{fig:investigate_stress_drifts}
\end{figure}
 
The reference system shown in Fig. \ref{fig:investigate_default} has a relatively high level of stress compared to the average for the dynamic stress case where $\dot \sigma \ne 0$.
To fix ideas, the average $m(\sigma)$ in Fig. \ref{fig:Softglass} (left) for the case of shear-banding is $\langle m(\sigma) \rangle = 0.65$ and its maximum is $\max(m(\sigma)) = 0.707$.
Without shear-banding the value of stress is uncapped, thus in Fig. \ref{fig:Softglass} (right) $\langle m(\sigma) \rangle = 1.99$ and $\max(m(\sigma)) = 3.76$.
However these high stresses are not sampled much for $|\phi| \gg 0$, as shown by the relative duration of the zoomed in avalanches.
Since we are ultimately looking to recover a system with dynamic stress it would be insightful to investigate the recovery of the system at a range of stress levels.
A high stress giving $m(\sigma) = 1.1$ (the reference value), a medium stress giving $m(\sigma) = 0.8$, and a low stress corresponding to $m(\sigma) = 0.5$ were chosen to be investigated.

At the high stress metastable states are observed, meaning high fluidity values are accessed for extended periods of time.
This results in a rich dataset with a wide range of fluidity values allowing for a good identification of the dynamics of the system.
At the lower two stresses these metastable states disappear.
There are still periods of high fluidity in the system, but as stress decreases they occur less frequently with lower amplitudes and shorter durations.

Fig. \ref{fig:investigate_stress_drifts} shows the recovered drift equations, with stress decreasing from left to right and an inset zooming in on the part of the data relevant for the corresponding $m(\sigma)$.
There is a clear trend of spurious oscillations (and errors) in the data moment becoming stronger and the signal produced by the $m(\sigma)x^3$ term becoming weaker.
The increase in the oscillations indicates that lower stress values require more time-steps than higher stress values in order for the KM moments to converge, or equivalently, the system to sample the larger $|x|$ values.

Of particular interest is whether the recovered equations for each stress level are comparable to each other, or whether the coefficients of the higher order $x$-terms change in any systematic manner.
The recovered drift equations for the three stress values are
\begin{alignat*}{4}
    \tilde A(x) &= (-0.28 \pm 0.01) && x^5 + (0.38 \pm 0.02) && x|x|   &&+ (-0.038 \pm 0.004)x \\
    \tilde A(x) &= (-0.37 \pm 0.04) && x^5 + (0.19 \pm 0.03) && x|x|   &&+ (-0.024 \pm 0.003)x \\
    \tilde A(x) &= (-1.2 \pm 0.5)   && x^5   + (0.7 \pm 0.5) && x^3|x| &&+ (-0.014 \pm 0.001)x 
\end{alignat*}
for $m(\sigma) = 1.1,\ 0.8,\ 0.5$ respectively.
The two higher stress values have the same form as each other, but very different terms to the true equation.
The lowest stress value misidentifies the form of the drift equation in a different way and has much higher errors due to the oscillations in the first KM moment.
The PDF, diffusion and forecasting for all three cases are shown in Appendix \ref{app:recovered_equations}.
The diffusion is recovered almost exactly for each of the different stress levels. 
Even though the correct form of the drift is not found, the forecasting for all stress levels is consistent with the true trajectory with $R^2$-scores of $R^2=0.67,\ 0.85,\ 0.98$ respectively.
There is a trend in the predictive ability where as stress decreases the predictive ability increases.
This trend is because the system becomes more diffusion (noise) driven as stress decreases, and the diffusion of the system is captured perfectly in each regression.

\subsection{Different multiplicative noise levels} \label{sub:multiplicative}

\begin{figure}
    \centering
    \includegraphics[width=0.32\linewidth]{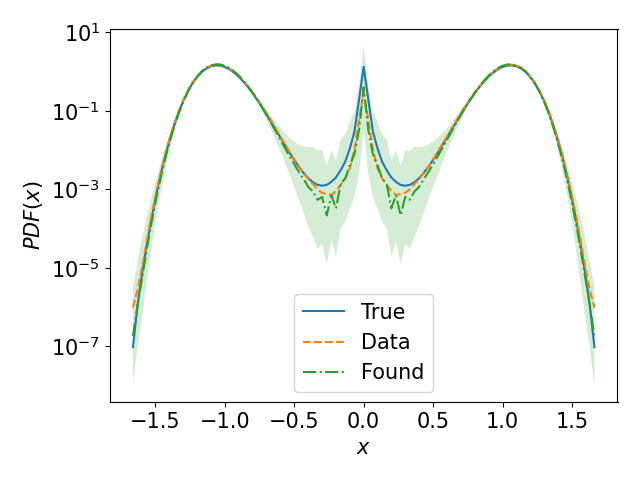}
    \includegraphics[width=0.32\linewidth]{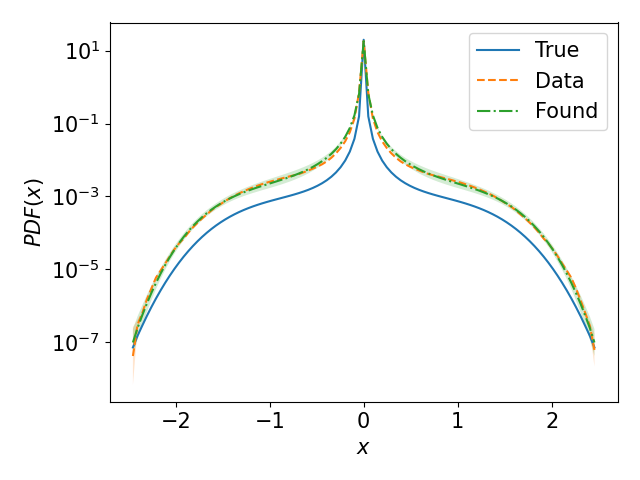}\\
    \includegraphics[width=0.32\linewidth]{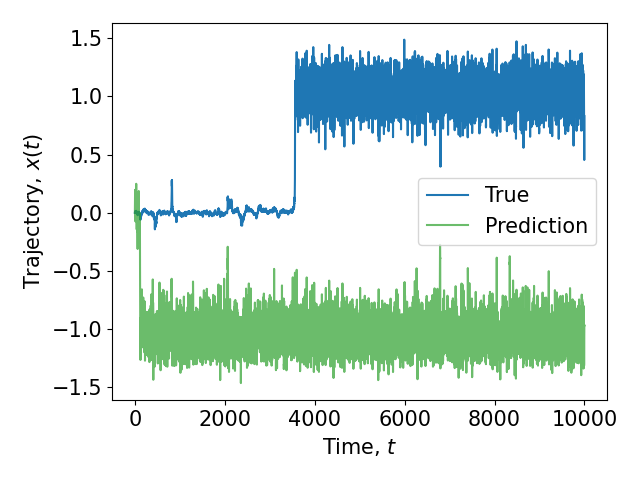}
    \includegraphics[width=0.32\linewidth]{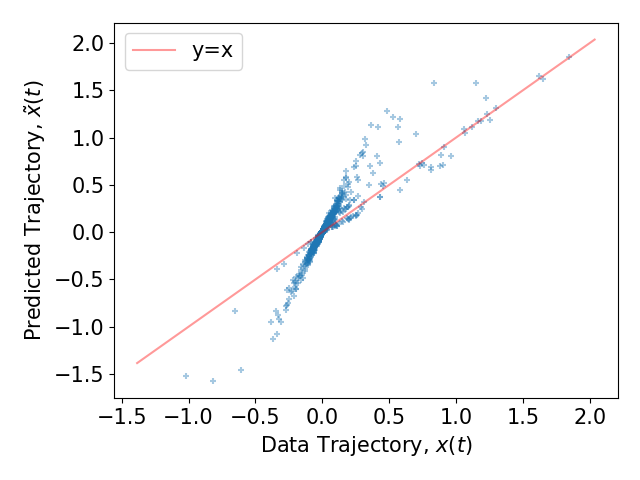}
    \caption{
        Left: The PDF (top) and predicted trajectory as time-series (bottom) for a system with minimum $\epsilon_1 = 2R = 0.032$.
        Right: The PDF (top) and predicted trajectory as scatter plot (bottom) for a large $\epsilon_1 = 0.5$.
        The large $\epsilon_1$ scores a scaled $(0.59\tilde x=x)$ $R^2$-value of $R^2=0.8$.
    }
    \label{fig:investigate_correlation}
\end{figure}

Our SDE (eqn. \eqref{eqn:softglass_const_stress}) is a 0D approximation requiring a system-size correlation \cite{muhren_avalanche_2026}.
This condition is fulfilled when $\epsilon_1 \geq 2R$.
The strength of the multiplicative noise term is governed by $\epsilon_1$ and thus responsible for the high fluidity values and large avalanches.
Once the avalanche occurs, the drift equation usually brings the fluidity quickly back to its equilibrium position around zero.
However, when $\epsilon_1$ is too small (or $m(\sigma)$ is large enough), there can exist meta-stable states \cite{benzi_cooperativity_2016}.
More detail concerning these meta-stable states is given in the discussion.

The left column of Fig. \ref{fig:investigate_correlation} shows the recovery for a system with minimum allowed value of $\epsilon_1 = 2R = 0.032$.
In this case the excited states are now very stable, with switching events occurring from positive to negative excited states passing through $x=0$ stopping only for a short time.
This is reflected in both the PDF (top panel) and in the true trajectory (bottom panel, blue).
In the PDF case there is high confidence in the stable states around $x\approx\pm1$ and low confidence in the middle region around $x=0$.
More concretely, this is shown in the trajectory where there is only a short duration of time where the state is close to $x=0$, before quickly jumping to an excited state and not returning to the ground state for the rest of the time.
Much longer simulations have a chance to switch between meta-stable states, though this is not shown in these short simulations.

A result of this metastability is that the switching regions between $x=0$ and the metastable states are ill-defined, which then results in a very large error in the recovered equations around this area.
As shown in Appendix \ref{app:recovered_equations} the drift is recovered with large error in this ill-defined region but low error everywhere else.
The diffusion has the correct form of $a + bx^2$, but has large error in both parameters.
The additive noise term recovered in this case is $\epsilon_0 = 0.003 \pm 0.009$, two orders of magnitude larger than the correct value with overwhelming error margin.
This results in the predicted trajectory instantly switching to one of the meta-stable states.

The right column of Fig. \ref{fig:investigate_correlation} shows a system with $\epsilon_1=0.5$.
The meta-stable excited states are completely destabilised by the large multiplicative noise, resulting in sharp spikes of fluidity.
The predicted trajectory slightly over-estimates the size of the fluidity spikes but is overall in good agreement with a scaled $R^2$-score of $R^2=0.8$ with scaling factor of $0.59$.

\section{Lattice-Boltzmann Application} \label{sec:LBA}

\begin{figure}
    \centering
    \includegraphics[width=0.6\linewidth]{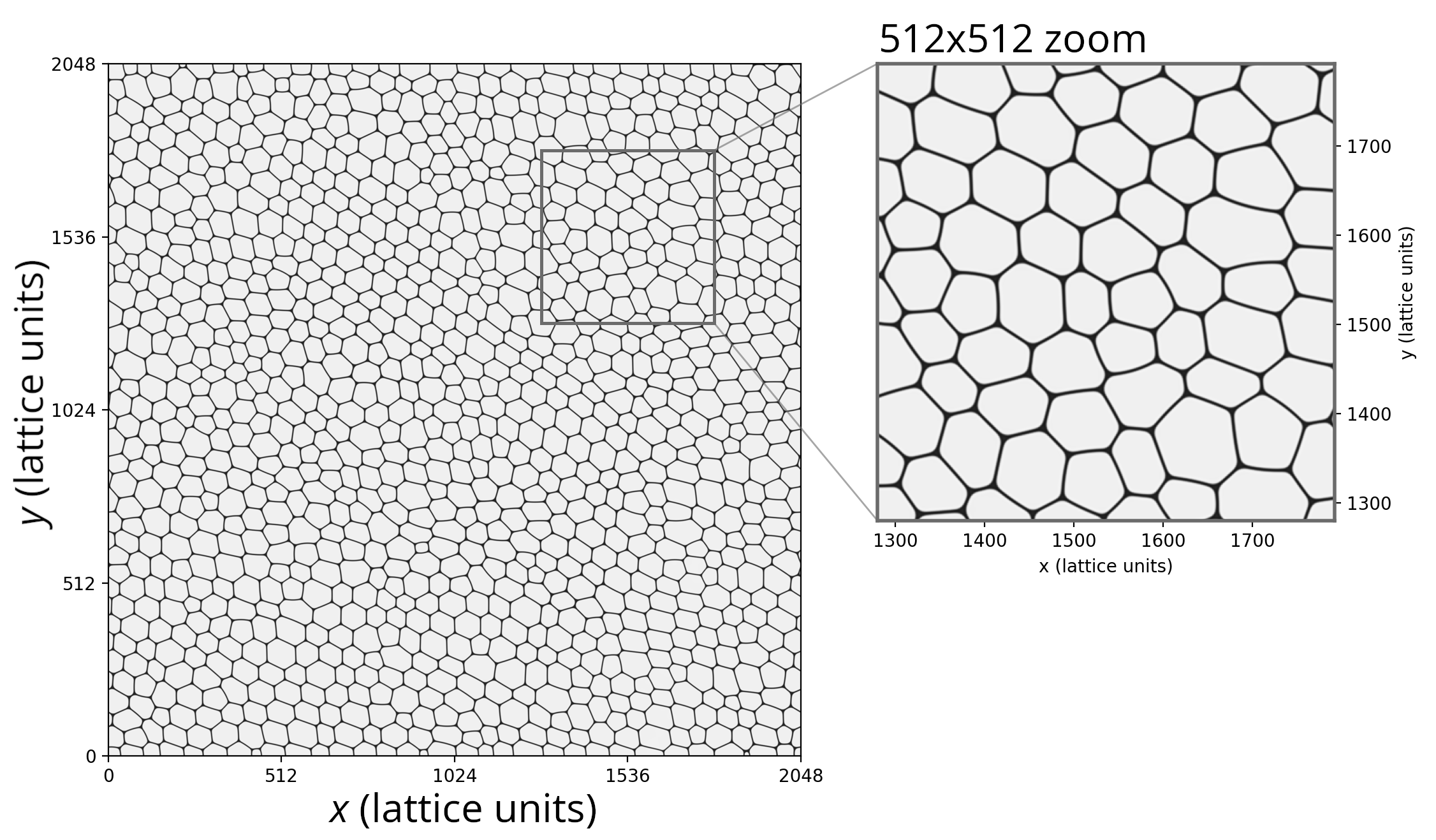}
    \caption{Physical setup of the Lattice Boltzmann simulations.
    Grey shapes indicate oil droplets which are emulsified in water (Black lines).
    A shear rate of $\pm \dot U/2$ is applied to the solid top and bottom walls of the simulation.
    The left and right walls are periodic.
    The length and height of the simulation is set to be $L=1$, split into $2048$ nodes.
    A zoomed in view of some of the droplets is shown on the right.
    }
    \label{fig:LB_setup}
\end{figure}
\begin{figure}
    \centering
    \includegraphics[width=0.3\linewidth]{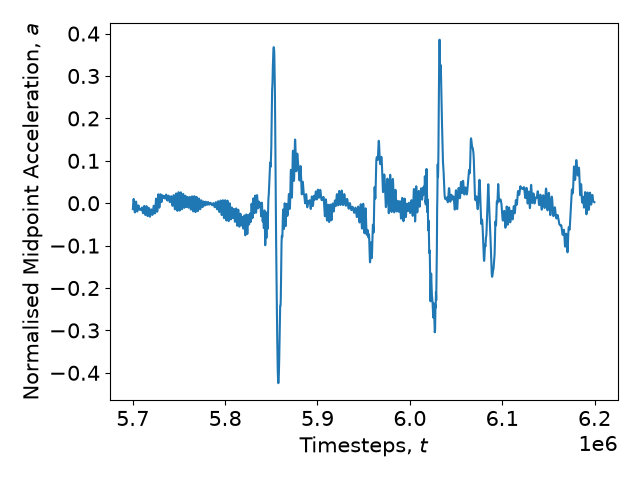}
    \includegraphics[width=0.3\linewidth]{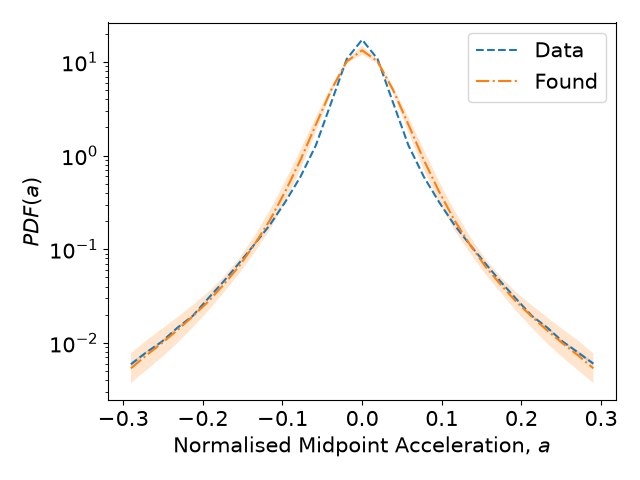}\\
    \includegraphics[width=0.3\linewidth]{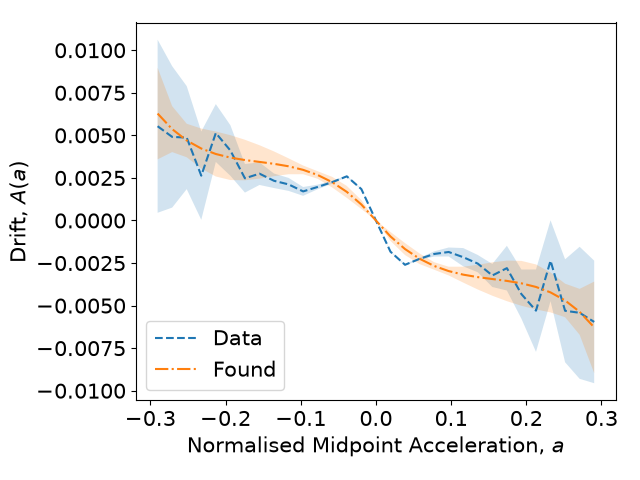}
    \includegraphics[width=0.3\linewidth]{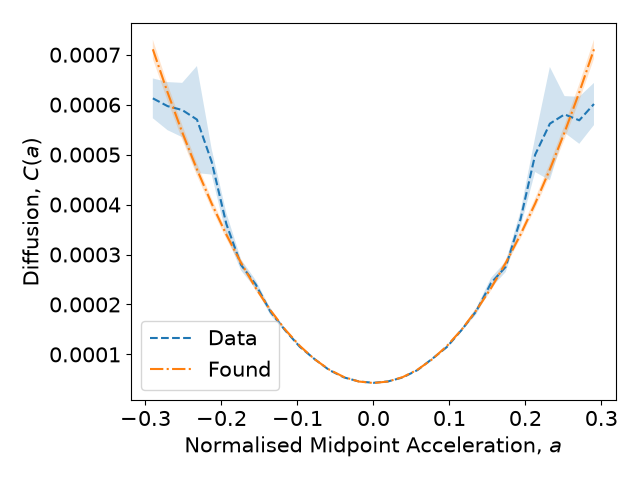}
    \caption{Top left: Normalised midpoint acceleration, $a$, of the LB system as a function of time.  
    Probability distribution (Top right), drift (Bottom left), and diffusion (Bottom right) for the acceleration data (blue dashed) overlaid with fitted equations from the proposed method (orange dot-dashed).
    Uncertainty for the data and fitted functions are given as shaded regions, calculated via bootstrapping.}
    \label{fig:LB_acceleration_du0.00125}
\end{figure}

Using this working method, and knowing the limitations imposed by the dynamics and described above, we move on to apply it to a system where mesoscopic equations are known, but equations for emergent macroscopic observables are not known, if they exist at all
We use the Lattice Boltzmann (LB) model for a soft glass from \cite{benzi_mesoscopic_2009}.
A square of side length $L=1$ is simulated with $N=2048^2$ lattice locations.
A velocity of $\dot U / 2 = \pm 0.00125 / 2$ lattice units per time-step is applied at the solid top and bottom ($y=1$ and $y=0$ respectively) of the system, resulting in a overall shear rate of $\dot{\gamma} = 0.00125$ per time-step across the system.
In Appendix \ref{app:LB_data} similar results for a higher shear rate of $\dot{\gamma}=0.002$ are given.
The system is periodic in $x$, similar to a Couette flow.
From the setup of the system we expect that the time averaged velocity of the middle channel ($y=1/2$) of the system should be zero.
In general the time-averaged velocity of the system at all points should be zero as the shear stress below the yield stress 
, thus is not flowing.

Ideally the stress and fluidity would be extracted from the system and equation recovery performed on that data, similar to the above fluidty SDE.
Stress is an explicit quantity calculated in the model so is easy to extract, in this case we look at the shear stress component, $\sigma_{xy}$.
Fluidity (or viscosity) is not defined in the LB system, thus a proxy quantity is required.
There have been two quantities which could be used as a fluidity proxy: acceleration, $a$, and $A_{sup}$.
The formal definition of acceleration and $A_{sup}$ is given in \cite{benzi_earthquake_2016}.
In Figs. 3 and 4 of that paper the correlation of these quantities with stress drops is shown which is similar to the behaviour seen in Fig. \ref{fig:Softglass}.
We chose acceleration of the fluid fields within the system as it appears qualitatively similar to $\phi$, and is a signed quantity, which can be plugged directly into our method.
In particular we look at the midpoint acceleration, 
\begin{equation}
    a = \left\langle a_x(x, y=1/2) \right\rangle,
\end{equation}
which is defined as the average over $x$ of the acceleration in the $x$ direction of the fluid field on lattice points at $y=1/2$.
The link to fluidity would be that areas of the system which are accelerating or decelerating are free to move 
and play the role of the order parameter of the system.

In keeping with the previous results in this paper, we do not look at the stress and assume that it is constant.
This is in general not a valid assumption, in this case the bulk stress of the system varies around the mean value by roughly $6\%$, which for our purposes is reasonably constant. 

The acceleration data is given in terms of lattice units per time-step squared which can be quite small, therefore we normalise the data so the maximum absolute acceleration is equal to one.
Fifty separate LB runs were performed where $40 000$ snapshots were recorded for each run, resulting a dataset of $2\times10^6$ data points.
In this case the PDF was stationary in the region $-0.3 < a < 0.3$ and the moments were close to being converged in the same range (see Appendix. \ref{app:LB_data} for details).
This particular cut-off value was chosen as a compromise between including the spikes of the acceleration and having the drift and diffusion be converged.
As shown in the top left panel of Fig. \ref{fig:LB_acceleration_du0.00125}, the range $\pm0.3$ for the acceleration still includes the extreme spiking events we are interested in. 
We bootstrap all the data with $K=20$ bootstraps, and use $N=31$ evaluation points for the PDF and moments.
The same libraries as the fluidity data are used, with the addition of a sign function $H(x) = x / |x|$ ($H(0)=0$) which takes the place of a constant term in the drift library.

Fig. \ref{fig:LB_acceleration_du0.00125} displays a short window of the time-series for acceleration, as well as the PDF and moments.
Overlaid on the PDF and moments is the result of the regression,
\begin{align}
    \tilde A_{2}(a) &= -0.042 a + 0.10 a|a|,\\
    \tilde A_{3}(a) &= -0.05 a + 0.2 a|a| - 4 a^5,\\
    \tilde B^2(a)   &= 8.55\times10^{-5} + 0.0159a^2,
\end{align}
for the drift (two-term solution) and diffusion respectively, as well as the PDF which comes from solving eqn. \eqref{eqn:fokker-planck}. We also present the drift solution including three terms, see $\tilde A_{3}$.
In Appendix. \ref{app:LB_data} the errors for these equations are presented, with the key takeaway that the errors in the diffusion are small, errors in the three-term drift are large (especially $a^5$), and errors in the two-term drift are smaller but still significant.
We see that the form of the diffusion is the same as for the fluidity model, with coefficients of similar magnitudes as those considered.
The form of the drift for acceleration is somewhat different to the fluidity drift.
These two facts together suggest that the acceleration is a good proxy for the extreme nature of the events (controlled mainly by the diffusion) but does not act as a good proxy for the time-series shape (controlled mainly by the drift).

Here we report both the two-term and three-term drift equations since they are very close in terms of error-value.
It is worth noting that the form of the drift with only two terms does not have a bounded energy ($V(a)=-\int A(a)da$), whereas the form with three terms does have a bounded energy, but much higher coefficient errors.
The three term form has a triple well structure similar to the fluidity model drift, but the coefficients are insufficient to produce a trimodal distribution in the PDF.

The pdf found for either the two-term (Fig. \ref{fig:LB_acceleration_du0.00125}) or three-term drift (Appendix. Fig. \ref{appfig:LB_acceleration_du0.002}) is quite good with a small deviation around $a=0$ due to not exactly fitting the drift.

Overall we believe the method has performed well to recover a set of equations for this completely unknown system.

\section{Discussion} \label{sec:discussion}
{
The dynamics of our system is in general strongly intermittent.
If a dataset is too small there is a possibility that not all the phase-space is explored or that the moments do not converge to their true values.
The same is true for certain values of the parameters.
Additionally, in our equation recovery method, there is an assumption that the stationary Fokker-Planck eqn. \eqref{eqn:fokker-planck} describes the probability distribution of the dataset used, i.e. that there is no time evolution of the PDF of the dataset.
We therefore need to check if the time-series is stationary.
A simple test of stationarity is to split the dataset in two halves and form two PDFs.
If the PDFs are sufficiently similar then the dataset is stationary.
A short test of the stationarity is undertaken in Appendix \ref{app:stationary} with the result that datasets with size of order $10^8-10^9$ data points should be used to accurately recover eqn.\eqref{eqn:softglass_const_stress}.

An additional test of this stationarity occurs when generating the bootstrap.
If the original dataset is stationary then resampling the dataset should not have a large effect on the resampled PDF.
If this is the case then the variance between all the bootstrapped PDFs should be minimal.
In all of the bootstrapped datasets in this paper, the error in the PDFs is negligible, indicating stationarity.

As seen in the left column of Fig. \ref{fig:investigate_correlation} the size of the dataset is not the only requirement for the whole phase space to be explored.
In the case of overall low multiplicative noise (small $\epsilon_1$), there is only an extremely weak metastable point around $x=0$, which is difficult to return to after the trajectory has moved away from it.
Reducing the error in the moments and PDF will not be improved by collecting more data from one trajectory, but instead would need to come from multiple trajectories.
These smaller trajectories could come from a sweep of initial conditions ensuring that all evaluation points have enough data to converge.
However this would result in a PDF which is not reflective of the steady-state PDF of the system.

{
The original LR paper \cite{callaham_nonlinear_2021} found the functional form for $B(x) = \sqrt{2C(x)}$.
This ensured that the recovered equation always had a positive $C(x)$.
Since the diffusion in eqn. \eqref{eqn:softglass_fluidity} involves a square root we instead chose to optimise for $C(x)$ directly.
This does however come with the downside that $C(x)$ is not guaranteed to be positive, which can cause problems when then taking a square-root to obtain $B(x)$.
Solutions to this include restricting the domain of the input parameters, or using a minimisation scheme that handles invalid values such as $\inf$ and returning an invalid value when $C(x)$ evaluates as negative.
The Nelder-Mead scheme is robust to these invalid values as long as the initial guesses are within the allowed domain.
The Powell scheme, which we prefer for other reasons mentioned above, is not as robust to invalid values, but a penalty scaling when evaluating a negative value would have a similar effect.
This scaling would need to be carefully tuned to the dataset.
The choice of minimisation scheme should not effect the validity of the solution found, but can result in a slightly more stable minimisation. 

An additional constraint for the PDF of the system to be normalisable is that the effective energy functional of the SDE,
$$
V_{eff}(x) = -\int^x \frac{A(x) - \frac{\partial C(x)}{\partial x}}{C(x)}dx,
$$
has limits 
$$
\lim_{x\to\pm\infty}V_{eff}(x)=+\infty.
$$
This is not a fully sufficient requirement for normalisation, but could help to stabilise the regression.
An alternative weaker constraint (derived in the case of constant diffusion or physical reasoning) is to ensure that the energy functional for the drift,
$$
V(x) = -\int^x A(x)dx,
$$
has limits
$$
\lim_{x\to\pm\infty}V(x)=+\infty.
$$
Both of these constraints can be added to the regression in a similar way to the positivity of the diffusion, but were not needed in the presented cases.
}

{
Errors for the model coefficients were estimated using similar ensembling methods to those proposed in \cite{fasel_ensemble-sindy_2022}.
In particular we bootstrap the data points in our trajectory information to generate different Kramers-Moyal moments.
Each of these KM moments can be used to find a different set of model coefficients, from which a mean and standard deviation can be found.
This is not be a true error estimate, but an indication of the confidence of recovering the same model from a different random trajectory.
A more formal way of obtaining an error estimate in the model parameters would be to use a Bayesian method such as \cite{galioto_bayesian_2020, mathpati_discovering_2024}, which we will implement at a later stage.
}

{
\begin{figure}
    \centering
    \includegraphics[width=0.35\linewidth]{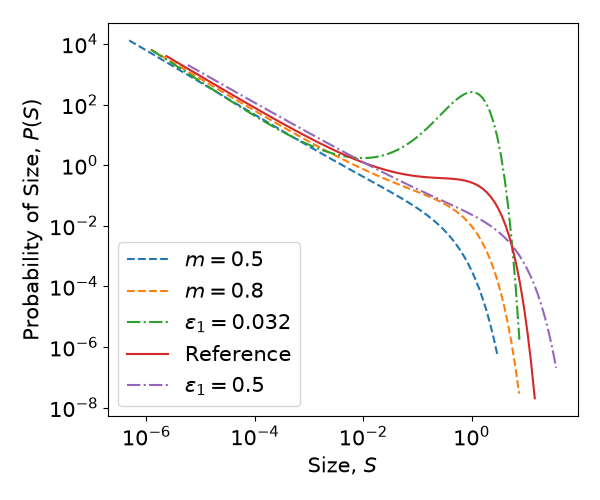}
    \caption{Probability distribution of event size on a log-log scale for the reference system (red solid), as well as changing $\epsilon_1$ (green, purple, dot-dash) and decreasing $m$ (blue, orange, dashed). In this case the metastable states result in a bump at large sizes, similar to characteristic earthquakes \cite{ben-zion_collective_2008}.}
    \label{fig:default_size_scaling}
\end{figure}
In the results section, we showed that our recovered SDE was able to forecast the avalanches in time, provided we had access to the noise. In practice the noise is not available, but we still can estimate the expected statistics of the data without identifying individual avalanches.
In studies of avalanches, predicting the frequency of different avalanche sizes is important for risk assessment.
Upon identifying the size $S$ of an avalanche with the energy dissipated during the avalanche time $t_e$, one can write
\begin{equation}
    S = \int_{t_e} \sigma\frac{d\sigma}{dt} dt,
\end{equation}
For our system the stress is fixed, so this definition of size breaks down.
Using the above size definition, Muhren et al. \cite{muhren_avalanche_2026} showed that there is a scaling relation between size and fluidity given by
\begin{equation} \label{eqn:size_relation}
    S \sim \phi^4.
\end{equation}
We propose to use this scaling as a useful proxy in the constant stress case.

Equation \eqref{eqn:size_relation} can then be used to transform the PDF for $\phi$ into the PDF for size of events, $S$, as 
\begin{equation} \label{sfromf}
    P(S) = P(\phi) \frac{d\phi}{dS} = \frac{P(\phi)}{4\phi^3},
\end{equation}
where the proportionality factor will be absorbed by ensuring the normalisation of the PDF.
The graph of $\phi^4$ for the different cases is shown in Fig. \ref{fig:default_size_scaling}.
The size distribution shows two characteristic features, the first is a power-law scaling for small sizes which is reminiscent of the Gutenburg-Richter law, and for certain parameters a bump at higher sizes (due to a meta-stable state at large stress) is reminiscent of characteristic earthquakes, the occurrence of which is not fully understood in seismology \cite{ben-zion_collective_2008}.

In sections \ref{sub:stress} and in \ref{sub:multiplicative} we see meta-stable states in the PDF and trajectories change depending on values of $m(\sigma)$ and $\epsilon_1$.
These states are due to additional minima in the effective potential function for the system, given by 
\begin{equation}
    V_{\text{eff}}(x) = -\int^x \frac{A(x') - \partial C(x')/\partial x'}{C(x')}dx'
\end{equation}
where the PDF can be formed as $P(x) = \exp(-V_{\text{eff}}(x))$ which is eqn. \eqref{eqn:sfp_soln_1var}.
In \cite{benzi_cooperativity_2016} the simpler case with constant stress and $\epsilon_1=0$ was considered, where these meta-stable states appear for $m > (27R/4)^{1/3}$.
We analyse more general systems with interacting parameters $R$, $m(\sigma)$, $\epsilon_0$ and $\epsilon_1$.
we observe the general trend that higher values of $m(\sigma)$ and lower values of $\epsilon_1$ lead to stronger meta-stable states which then contribute to the large avalanches in this bump, which in the limit of zero $\epsilon_1$ and high $m$ leads to the same results as in \cite{benzi_cooperativity_2016}.

Higher stress corresponds to a much more tightly packed system where small shifts in position are likely to result in large structural changes. 
These large changes require a large fluidity, thus feature in the mode as large avalanches of fluidity.
This creates a bias towards large avalanches.
The longer correlation time means the system takes longer to go in and out of a fluidised state. 
This results again in a bias towards large avalanches.

As noted in \cite{karimi_inertia_2017} there are many potential causes for these characteristic avalanches, which they attribute to a secondary time-scale introduced by inertia, viscoelasticity or retardation [see \cite{karimi_inertia_2017} and references therein]. We identified other reasons which might explain characteristic avalanche sizes in soft glasses.

The advantage of looking at the size $S \sim \phi^4$ is that it is easier to interpret than the distribution for $\phi$. We recognize the 'universal' power law for moderate event sizes and either an exponential tail or a bump for high sizes. Furthermore the equation recovery for one dataset gives as the parameters for drift and diffusion. We can then easily change individual parameters and study its effect on the size distribution by simply using eqn. \eqref{eqn:sfp_soln_1var} together with eqn. \eqref{sfromf}.
}

{
A kernel density method is used to estimate the PDF and the moments, which helps to smooth the PDF and moments.
However this smoothing has a negative effect on the peak of the PDF if it is not sufficiently resolved by the data.
In particular the recovery of the additive noise term in all examples is slightly larger than the true value because of this effect.
The analytical PDF expression (eqn. \eqref{eqn:sfp_soln_1var}) at $x = 0$ is given by
$$
    P(x=0) = \frac{P_0}{\epsilon_0},
$$
where $P_0$ is such that the PDF is normalised. 
The recovery of the additive noise term is thus directly related to the size and shape (particularly sharpness) of the peak of the PDF.
The KDE can cause this sharp spike to be spread out over the surrounding points.
This then leads to a general increase in the rest of the PDF after normalisation.
The under-estimation of the peak then leads to an over-estimation of the value of $\epsilon_0$.
A similar effect can occur in the diffusion data.
The value of the diffusion at $x=0$ is $C(x=0) = \epsilon_0/2$, thus when the KDE smooths the bottom of the diffusion and pulls the $x=0$ data point upwards then the value of $\epsilon_0$ recovered becomes larger than it should be.

Methods of combating this could include increasing the number of evaluation points for the Kramers-Moyal averaging in order to resolve the peak well enough, or to use log-spaced bins to sample the peak more effectively while not over sampling the tails of the PDF where there is inherently less data.
The former would slow down the regression as the SFP solver would need to solve a much larger system than current.
The latter would require a complete rewrite of the SFP solver into log-spacing, which may again heavily slow down the regression.
Alternatively, the analytic solution eqn. \eqref{eqn:sfp_soln_1var} can be used to give the PDF corresponding exactly to the given drift and diffusion, but this solution is not available for multivariable systems such as the dynamic stress system.
}

{
In our investigations we found that the pseudo-regularisation from the divergence of the PDF was extremely information rich.
For example, with only the PDF divergence it is possible to recover the equations for the drift and diffusion of a system within a common scaling factor.
The scaling factor can then be found by fitting the KM moments or setting one of the parameters to be equal to a chosen constant.
This behaviour results from the Fokker-Planck eqn. \eqref{eqn:fokker-planck} which is invariant to a scaling of $A$ and $C$ as long as the PDF is stationary.

In all the cases presented, the functional form of the diffusion was learned correctly, and the found equation for the drift usually fitted the drift data very well.
However, in all cases the functional form of the drift was extremely different from the true functional form.
This does not (for the most part) impact the predictive ability of the recovered equations, but does raise issues for the interpretability of the recovered equations.
In this case it seems that in order to fit the PDF and drift correctly a simple triple well potential of the form,
$$
V(x) = \frac{a}{2}x^2 - \frac{b}{4}x^{4} + \frac{c}{6}x^{6},
$$
is required as this results in three stable states depending on the values of $a,b,c > 0$.
If absolute terms are ignored then this potential (and it's corresponding drift of $A(x)=-ax + bx^3 -cx^5$) are the lowest order way to have a triple well.
With absolute terms of the form $x^{2n-1}|x|$ replacing even orders of $x$, we can have many more triple well potentials, including the one we interested in eqn. \eqref{eqn:softglass_const_stress}.
This non-uniqueness is the reason why the functional form of the drift appears different between each parameter set considered.
}

\section{Conclusion} \label{sec:conclusion}
We have presented a variation on the method of Langevin regression based on a split recovery of the drift and diffusion where, instead of learning both at the same time, each is learnt independently and then combined for the final result.
Using bootstrapping of the original trajectory we also established some confidence intervals for our Kramers-Moyal moments and the recovered equations.
These confidence intervals are a potential first step towards a Bayesian method of recovery.

Using this modified method, we have shown that the recovery of an SDE describing the fluidity of a fixed-stress soft glass system is possible for a range of different model parameters which have close connections to the physical parameters of a Lattice-Boltzmann simulation of amorphous systems. 
The dynamics of our SDE is highly variable depending on the input parameters. While we did not always exactly recover all the parameters of the drift, the forecasting power of the recovered equation was quite acceptable. 
This suggests an inherent non-uniqueness in the equation describing a certain observed dynamics.
This is the first step towards recovering an SDE from (coarse grained) LB data allowing for the forecasting without running the expensive LB simulation.
Since we have shown that the fluidity model by itself is recoverable for different constant stress values, the next step will be to recover a coupled fluidity and stress system using our proposed symbolic method.

We further illustrated our modified method to recover an equation for the acceleration of a LB soft glass system, where acceleration is taken as a proxy for fluidity.
Next steps in this direction would be the recovery of a coupled system of acceleration and stress (similar to the SDE for coupled fluidity-stress) and recovery of other proxies for fluidity to see if any of them give similar results to either the equation for acceleration or fluidity.
The LB simulations have various quantities which would be interesting to sweep over to provide insight into connections between the coefficients of terms learnt and the physical parameters of the LB model. 

\section*{Declaration}
This work was financed by NWO grant number DEEP.NL.2023.001, \url{https://doi.org/10.61686/UWCJU92008}, from Dutch National Science Foundation.
Code, processed fluidity data, and Lattice Boltzmann data can be found at \url{https://github.com/ZachMcBreartyUU/langevin_softglass}.

\bibliographystyle{RS}
\bibliography{references}

\newpage

\appendix



\appendix

\section{Finite-time effects for soft glass} \label{app:finite_time}

\begin{figure}[b]
    \centering
    \includegraphics[width=0.5\linewidth]{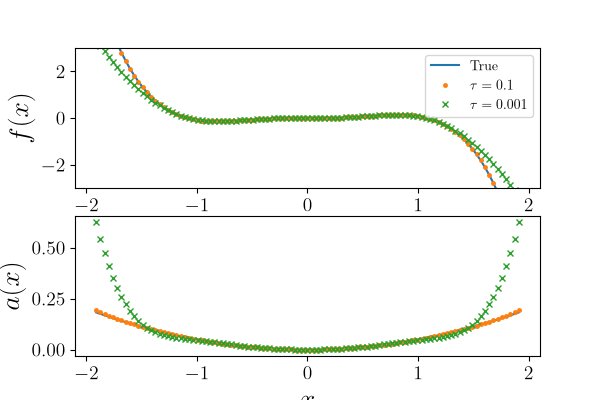}
    \caption{True drift and diffusion (blue solid line) overlaid by the finite time corrected moments for ${dt}=0.1$ (orange points) and ${dt}=10^{-3}$ (green crosses)}
    \label{fig:finite_time}
\end{figure}

This section gives results indicating that the choice for sampling rate of $dt = 10^{-3}$ is sufficiently small to ignore finite time effects, and thus ignore the Adjoint Fokker-Planck solver (AFP).
Fig. \ref{fig:finite_time} shows the finite time effects for a sampling rate of $dt = 10^{-3}$ and $dt = 0.1$.
The effect of the used sampling rate of $10^{-3}$ is not noticeable on the drift and diffusion (the orange points perfectly lie on the blue unperturbed line).
The 100 times larger sampling rate shows large deviation, but only on the edges.

\section{Stationarity of the datasets} \label{app:stationary}

This section gives results about how much data is required from integration in order to obtain a stationary PDF / dataset.
In order to test a dataset for stationarity we take the dataset and split it in two, then if the PDFs formed by each half are similar to each other then the dataset is said to be stationary.
This was tested for eqn. \eqref{eqn:softglass_const_stress} with parameters $R=0.016$, $m=1.1$, $\epsilon_0 = 10^{-5}$, and $\epsilon_1=0.1$.
Dataset sizes of $N=10^7$, $10^8$, $10^9$ were trialled as shown in Fig. \ref{fig:stationary}

From left to right, the first dataset is clearly not stationary as the PDFs are remarkably different to each other.
Next the two PDFs are closer in alignment with much smaller variation, though both PDFs are not perfectly smooth.
The final set of PDFs are in almost exact agreement with each other, suggesting that this particular equation and parameters require datasets of the order of $10^9$ datapoints to be effective in capturing it's dynamics.

Similar information is shown in Figs. \ref{fig:stationary_mo1} and \ref{fig:stationary_mo2} for the first and second moments of the datasets.
As dataset size increases, the variation in the moments decreases in both magnitude and range.

\begin{figure}[b!]
    \centering
    \includegraphics[width=0.3\linewidth]{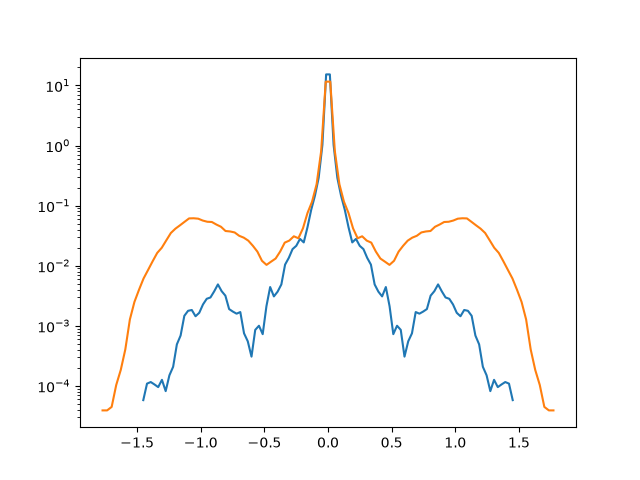}
    \includegraphics[width=0.3\linewidth]{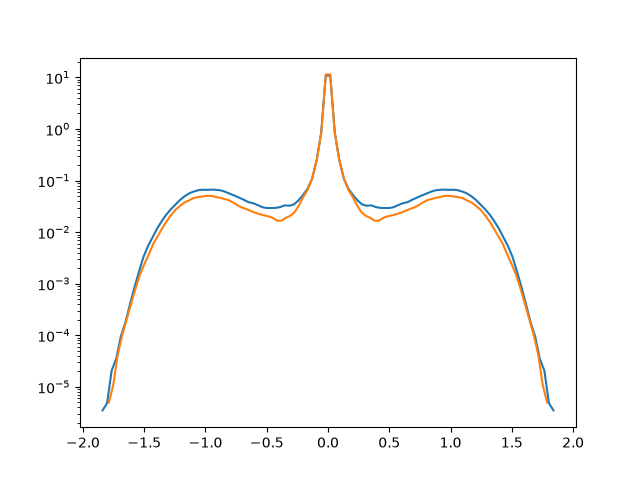}
    \includegraphics[width=0.3\linewidth]{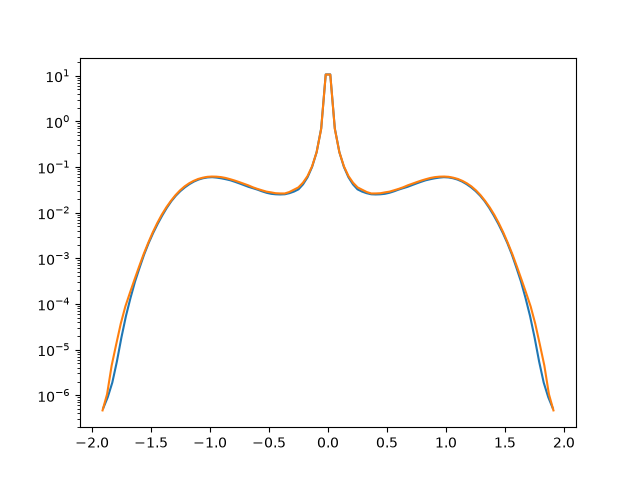}
    \caption{Testing of stationary datasets for parameters given in the text.
    Left: $N = 10^7$ datapoints. 
    Middle: $N = 10^8$ datapoints. 
    Right:  $N=10^9$ datapoints.}
    \label{fig:stationary}
\end{figure}

\begin{figure}
    \centering
    \includegraphics[width=0.3\linewidth]{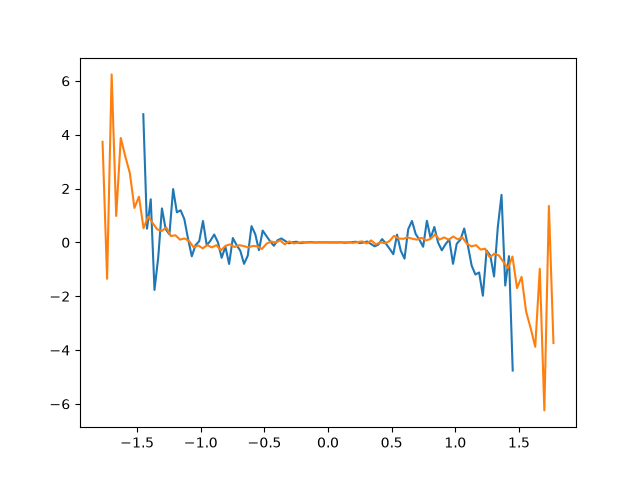}
    \includegraphics[width=0.3\linewidth]{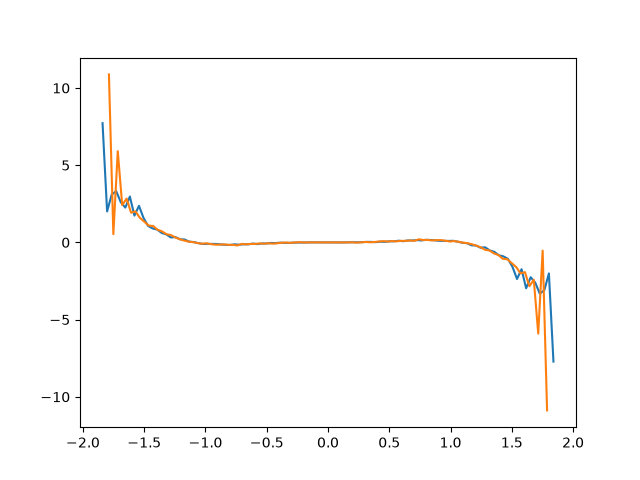}
    \includegraphics[width=0.3\linewidth]{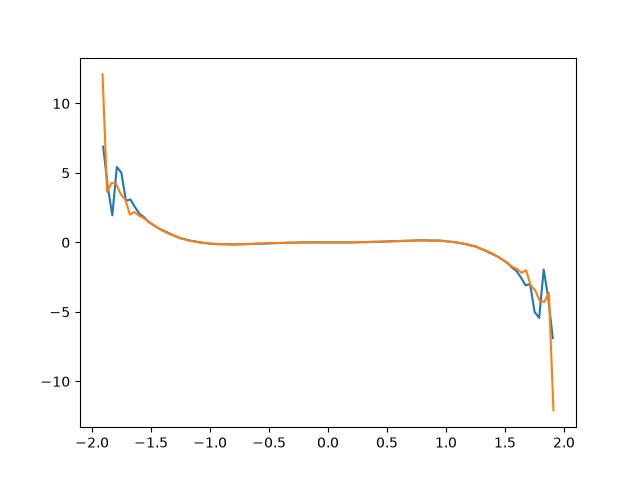}
    \caption{First moment (Drift) of the PDFs in Fig. \ref{fig:stationary}.
    Left: $N = 10^7$ datapoints.  
    Middle: $N = 10^8$ datapoints. 
    Right:  $N=10^9$ datapoints.}
    \label{fig:stationary_mo1}
\end{figure}

\begin{figure}
    \centering
    \includegraphics[width=0.3\linewidth]{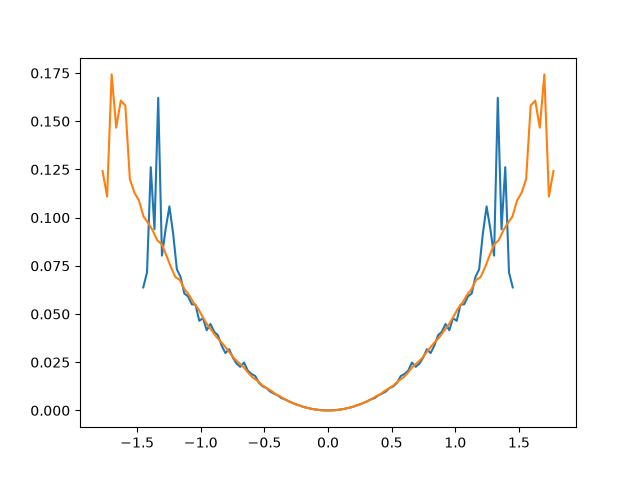}
    \includegraphics[width=0.3\linewidth]{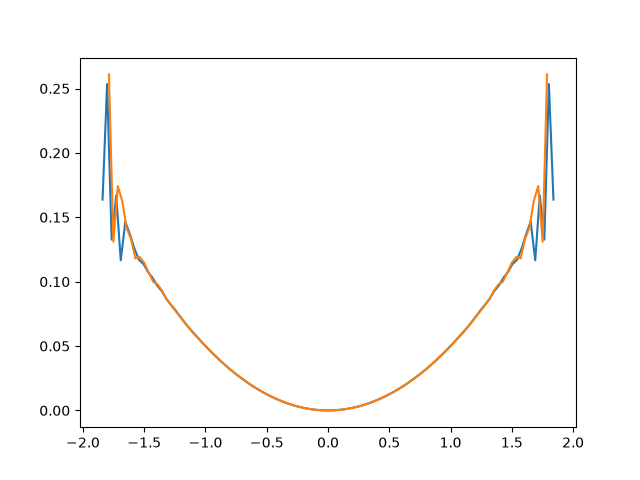}
    \includegraphics[width=0.3\linewidth]{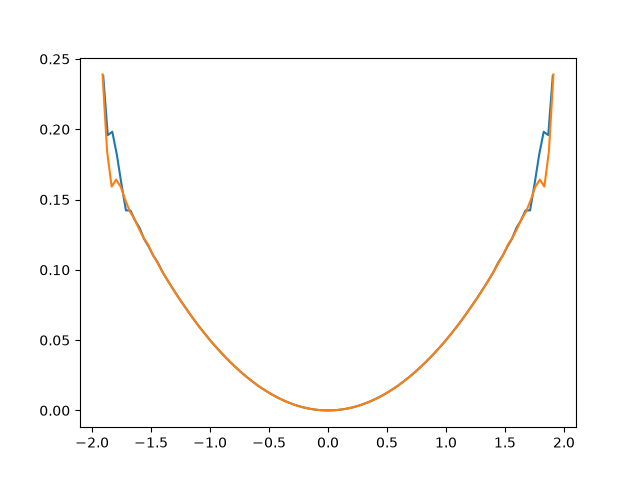}
    \caption{Second moment (Diffusion) of the PDFs in Fig. \ref{fig:stationary}.
    Left: $N = 10^7$ datapoints. 
    Middle: $N = 10^8$ datapoints. 
    Right:  $N=10^9$ datapoints.}
    \label{fig:stationary_mo2}
\end{figure}

\section{Recovered Equations} \label{app:recovered_equations}
This section of the Appendix gives the symbolic equations found for each result in Sec. \ref{sec:results}.
In each section the true equation is shown, and then followed by the recovered equation given with a tilde ($\tilde\ $).


The reference case Fig. \ref{fig:investigate_default} was recovered as
\begin{align*}
A(x) &= - x^3|x| + 1.1 x^3 - 0.016x\\
\tilde A(x) &= (-0.28 \pm 0.01) x^5 + (0.38 \pm 0.02)x|x| + (-0.038 \pm 0.004)x
\end{align*}
\begin{align*}
B^2(x) &= 0.1 x^2 + 1\times10^{-5}\\
\tilde B^2(x) &= (0.1003 \pm 0.0006) x^2 + (1.61\pm 0.07)\times10^{-5}
\end{align*}
The $R^2$-score for the prediction vs true ($\tilde x= x$) was $R^2=0.57$.
The $R^2$-score for the scaled prediction vs true ($0.7\tilde x= x$) was $R^2=0.67$.

\subsection{Additive noise}
\begin{figure}
    \centering
    \includegraphics[width=0.3\linewidth]{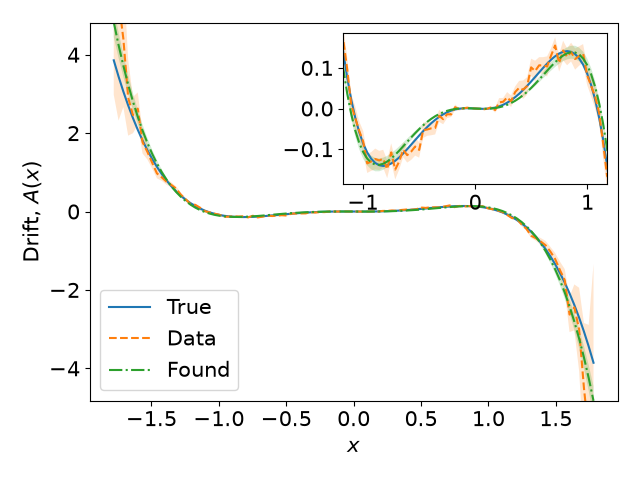}
    \includegraphics[width=0.3\linewidth]{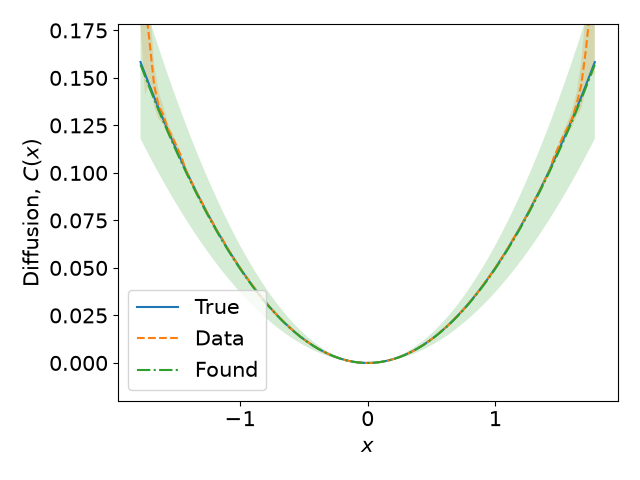}\\
    \includegraphics[width=0.3\linewidth]{lowernoise/PDF_log_true_kmcerr_founderr.png}
    \includegraphics[width=0.3\linewidth]{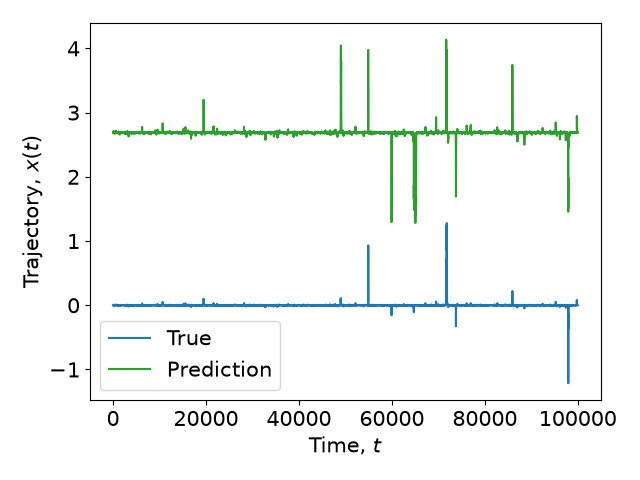}
    \includegraphics[width=0.3\linewidth]{lowernoise/prediction_scatter_yx.png}
    \caption{Low additive noise drift; diffusion; PDF; prediction}
    \label{fig:Noise_moments_low}
\end{figure}

\begin{figure}
    \includegraphics[width=0.3\linewidth]{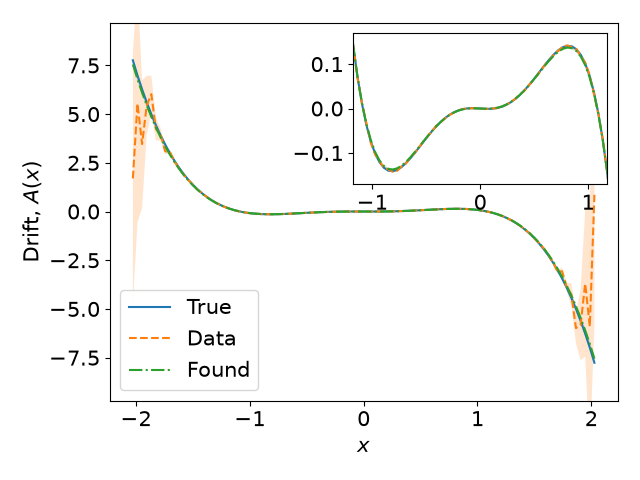}
    \includegraphics[width=0.3\linewidth]{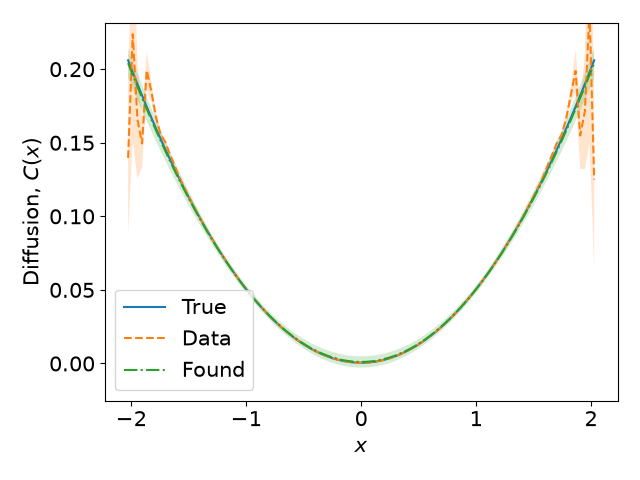}\\
    \includegraphics[width=0.3\linewidth]{highernoise/PDF_log_true_kmcerr_founderr.png}
    \includegraphics[width=0.3\linewidth]{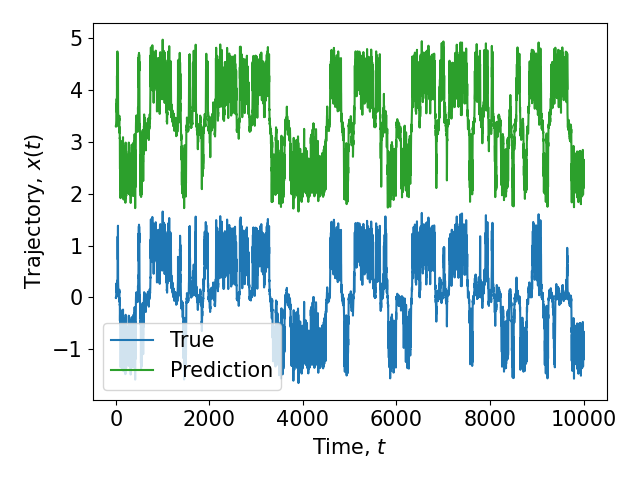}
    \includegraphics[width=0.3\linewidth]{highernoise/prediction_scatter_yx.png}
    \caption{High additive noise drift; diffusion; PDF; prediction}
    \label{fig:Noise_moments_high}
\end{figure}

Recoveries corresponding to Sec. \ref{sub:additive}, Fig. \ref{fig:investigate_noise}.

Low noise ($\epsilon_0 = 10^{-7}$) shown in Fig. \ref{fig:Noise_moments_low}:
\begin{align*}
A(x) &= -x^3|x| + 1.1 x^3 - 0.016x \\ 
\tilde A(x) &= (-0.011 \pm 0.003)x + (0.56 \pm 0.06) x^3 +(-0.45 \pm 0.04) x^5  
\end{align*}
\begin{align*}
B^2(x) &= 0.1 x^2 + 1\times10^{-7} \\ 
\tilde B^2(x) &= (7 \pm 3)\times 10^{-7} + (0.10 \pm 0.02) x^2
\end{align*}
The $R^2$-score for the prediction vs true ($\tilde x = x$) was $R^2=-2.7$.
The $R^2$-score for the scaled prediction vs true ($0.29 \tilde x = x$) was $R^2=0.24$.

High noise ($\epsilon_0 = 10^{-3}$) shown in Fig. \ref{fig:Noise_moments_high}:
\begin{align*}
A(x) &= -x^3|x| + 1.1 x^3 - 0.016x \\
\tilde A(x) &= (-0.97 \pm 0.02) x^3|x| + (1.06 \pm 0.03) x^3 +  (-0.012 \pm 0.003) x
\end{align*}
\begin{align*}
B^2(x) &= 0.1x^2 + 0.001 \\
\tilde B^2(x) &= (0.099 \pm 0.006) x^2 + (0.002 \pm 0.008)
\end{align*}
The $R^2$-score for the prediction vs true ($\tilde x = x$) was $R^2=0.82$.
The $R^2$-score for the scaled prediction vs true ($0.84\tilde x = x$) was $R^2=0.86$.

\subsection{Different stress levels}
\begin{figure}
    \includegraphics[width=0.3\linewidth]{lowerstress/moment1_true_kmcerr_founderr_inset.png}
    \includegraphics[width=0.3\linewidth]{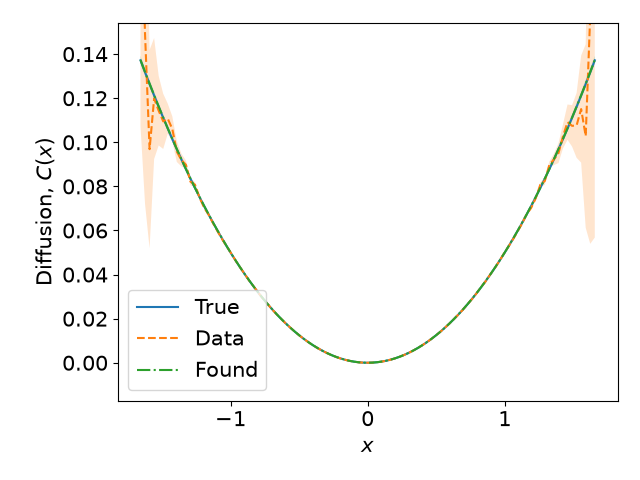}\\
    \includegraphics[width=0.3\linewidth]{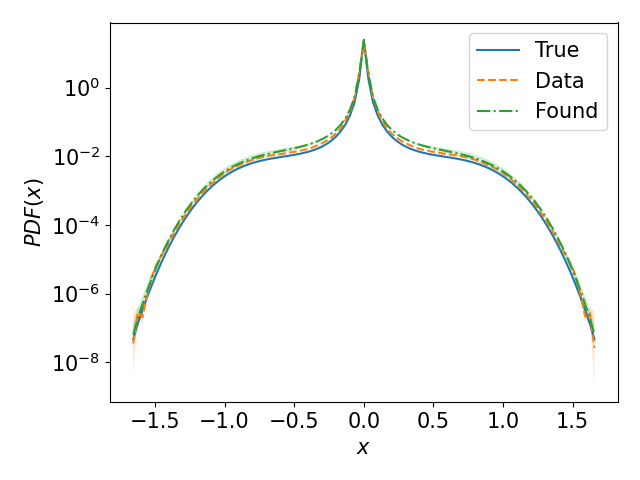}
    \includegraphics[width=0.3\linewidth]{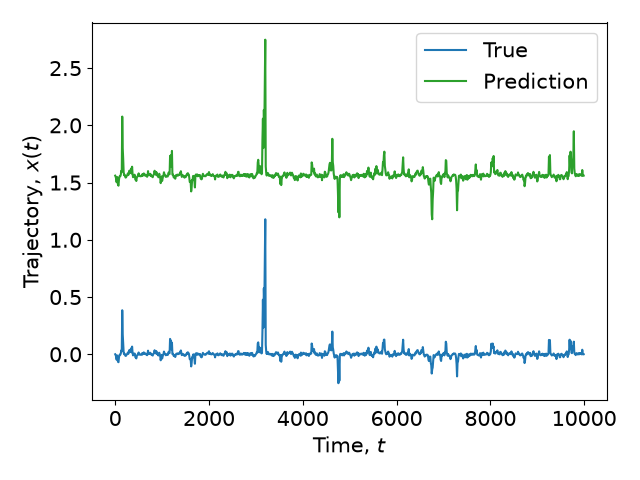}
    \includegraphics[width=0.3\linewidth]{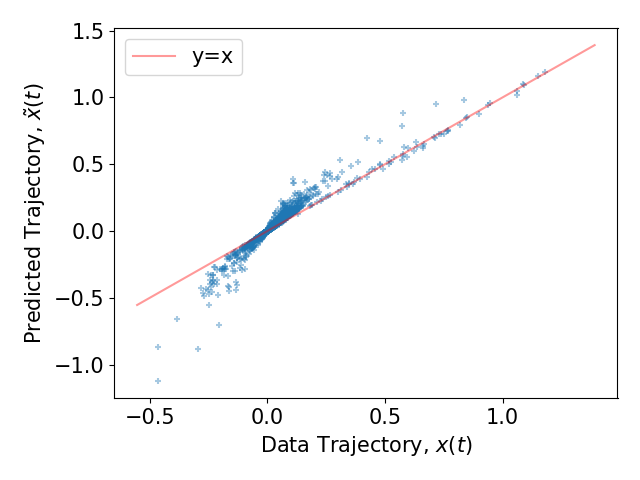}
    \caption{Medium stress drift; diffusion; PDF; prediction}
    \label{fig:Stress_moments_medium}
\end{figure}

\begin{figure}
    \centering
    \includegraphics[width=0.3\linewidth]{loweststress/moment1_true_kmcerr_founderr_inset.png}
    \includegraphics[width=0.3\linewidth]{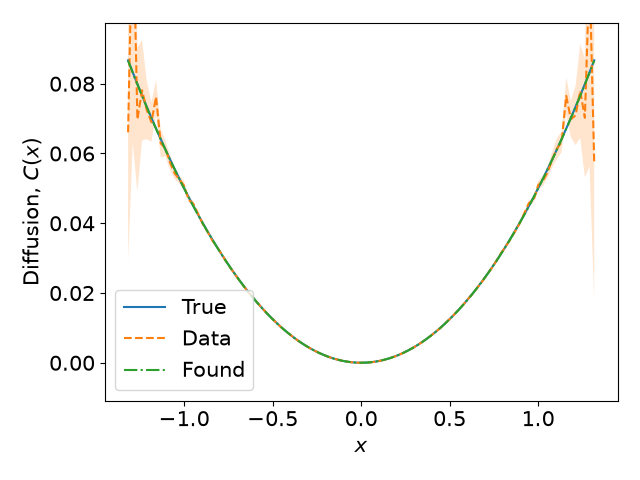} \\
    \includegraphics[width=0.3\linewidth]{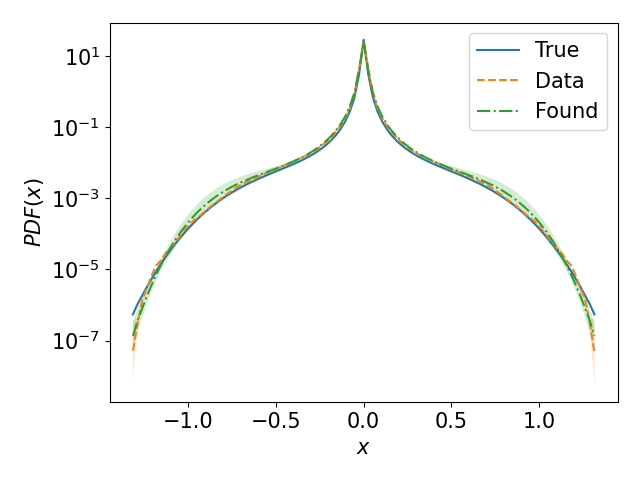} 
    \includegraphics[width=0.3\linewidth]{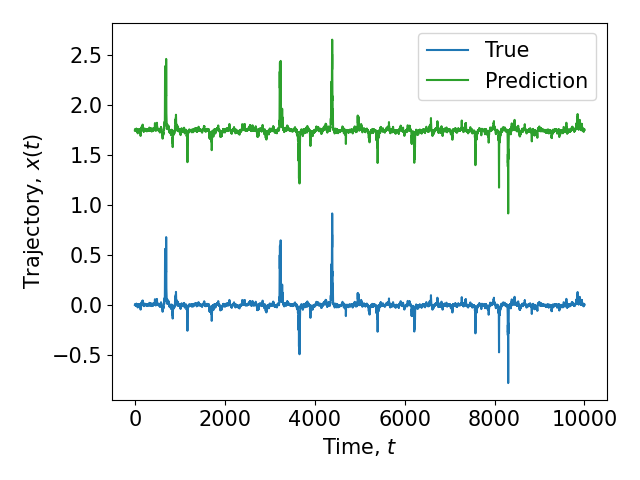}
    \includegraphics[width=0.3\linewidth]{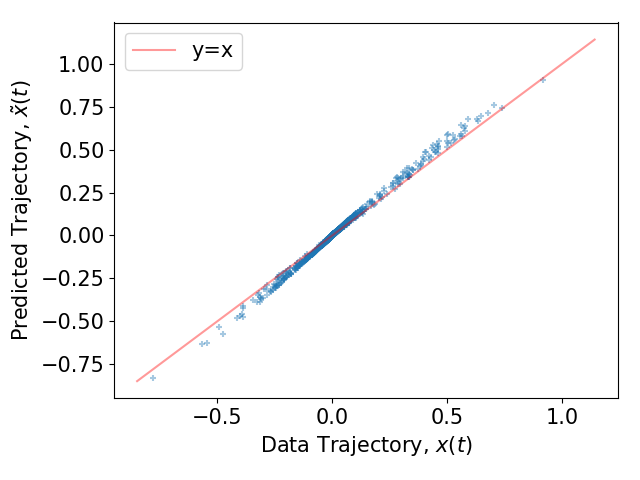}
    \caption{Low stress drift; diffusion; PDF; prediction}
    \label{fig:Stress_moments_low}
\end{figure}

Recoveries corresponding to Sec. \ref{sub:stress}, Fig. \ref{fig:investigate_stress_drifts}.

Medium stress ($m(\sigma)=0.8$) shown in Fig. \ref{fig:Stress_moments_medium}:
\begin{align*}
A(x) &= -x^3|x| + 0.8 x^3 - 0.016x \\
\tilde A(x) &= (-0.37 \pm 0.04) x^5 + ( 0.19 \pm 0.03) x|x| + (-0.024 \pm 0.003) x 
\end{align*}
\begin{align*}
B^2(x) &= 0.1 x^2 + 1\times10^{-5} \\
\tilde B^2(x) &= ( 0.100 \pm 0.001) x^2 + (1.64 \pm 0.03)\times10^{-5}
\end{align*}
The $R^2$-score for the prediction vs true ($\tilde x=x$) was $R^2=0.85$.
The $R^2$-score for the scaled prediction vs true ($0.78\tilde x=x$)was $R^2=0.92$.

Low stress ($m(\sigma)=0.5$) shown in Fig. \ref{fig:Stress_moments_low}:
\begin{align*}
A(x) &= -x^3|x| + 0.5 x^3 - 0.016x \\
\tilde A(x) &= (-1.2 \pm 0.5) x^5 + (0.7 \pm 0.5) x^3|x| + (-0.014 \pm 0.001) x 
\end{align*}
\begin{align*}
B^2(x) &= 0.1 x^2 + 1\times10^{-5} \\
\tilde B^2(x) &= (0.0999 \pm 0.0007) x^2 + (1.48 \pm 0.06) \times 10^{-5}     
\end{align*}
The $R^2$-score for the prediction vs true ($\tilde x=x$) was $R^2=0.98$.
The $R^2$-score for the scaled prediction vs true ($0.89\tilde x=x$)was $R^2=0.995$.

\subsection{Multiplicative noise / inverse correlation time}
\begin{figure}
    \includegraphics[width=0.3\linewidth]{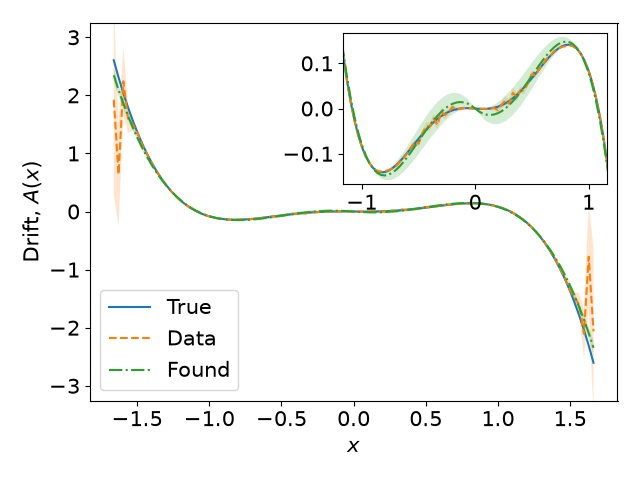}
    \includegraphics[width=0.3\linewidth]{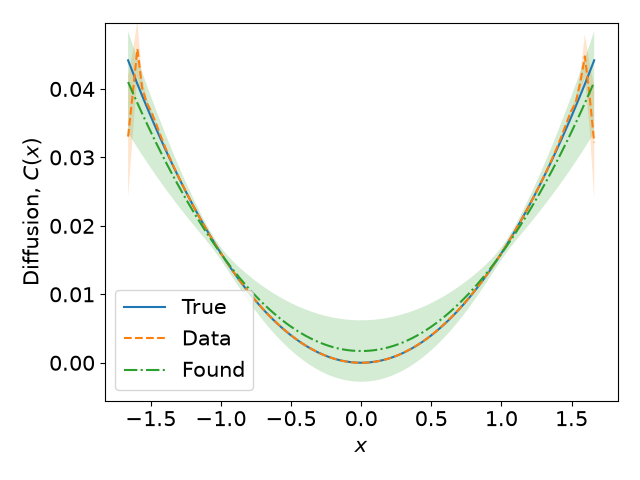} \\
    \includegraphics[width=0.3\linewidth]{lowestallowedcorrelation/PDF_log_true_kmcerr_founderr.png}
    \includegraphics[width=0.3\linewidth]{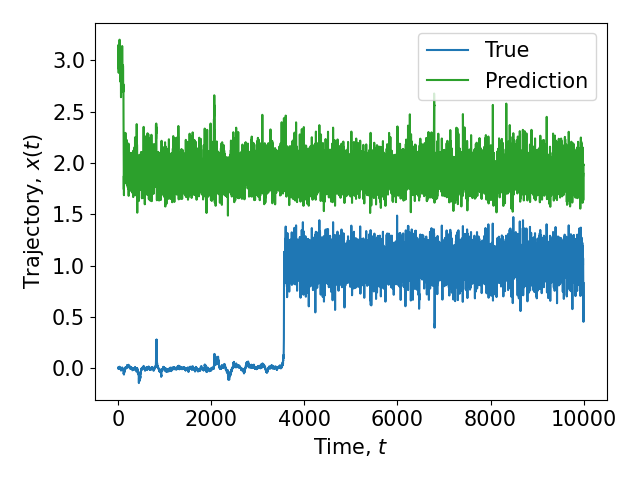}
    \includegraphics[width=0.3\linewidth]{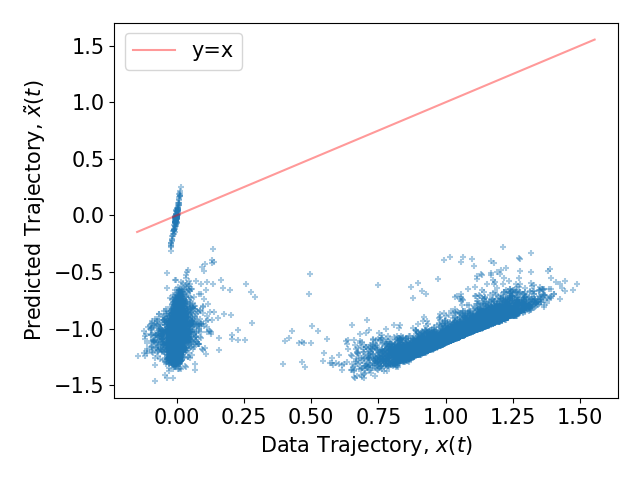}
    \caption{$\epsilon_1=0.032$ drift; diffusion; PDF; prediction}
    \label{fig:lowest_allow_Correlation_moments}
\end{figure}

\begin{figure}
    \includegraphics[width=0.3\linewidth]{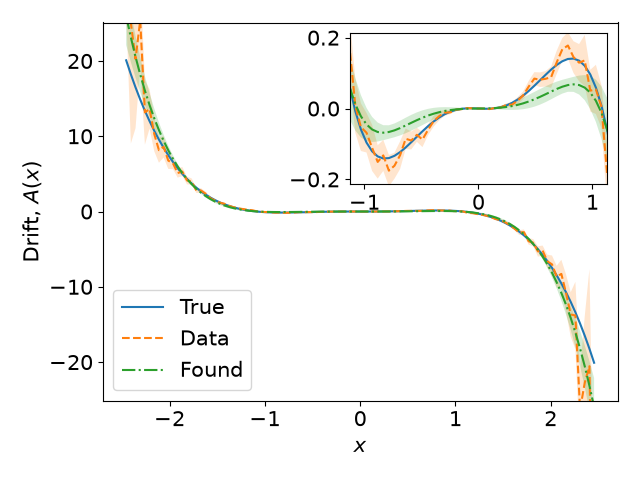}
    \includegraphics[width=0.3\linewidth]{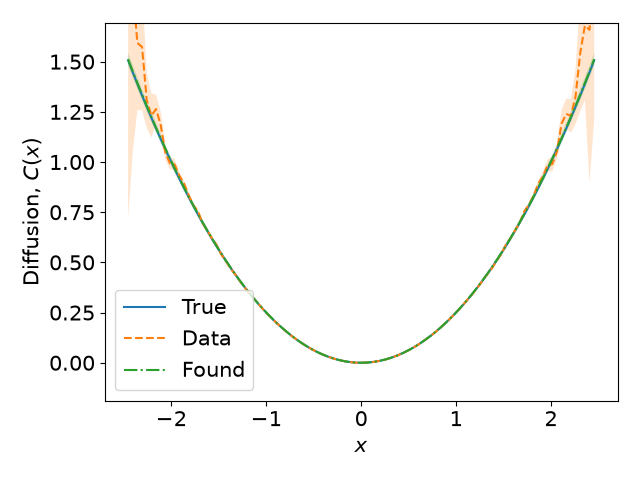} \\
    \includegraphics[width=0.3\linewidth]{highercorrelation/PDF_log_true_kmcerr_founderr.png}
    \includegraphics[width=0.3\linewidth]{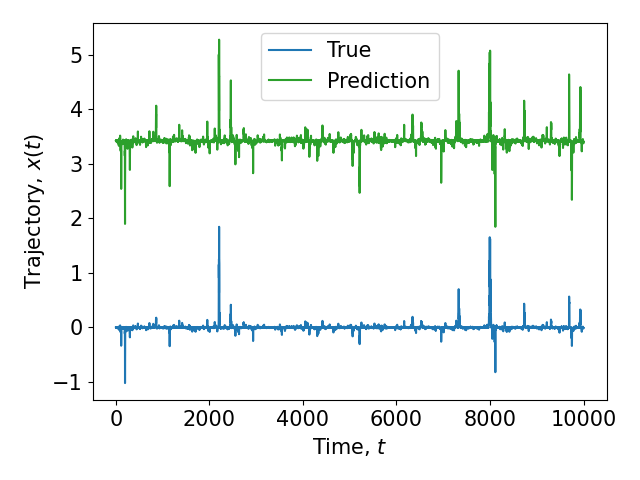}
    \includegraphics[width=0.3\linewidth]{highercorrelation/prediction_scatter_yx.png}
    \caption{$\epsilon_1=0.5$ drift; diffusion; PDF; prediction}
    \label{fig:higher_Correlation_moments}
\end{figure}

Recoveries corresponding to Sec. \ref{sub:multiplicative}, Fig. \ref{fig:investigate_correlation}.

Low correlation ($\epsilon_1=0.032$) shown in Fig. \ref{fig:lowest_allow_Correlation_moments}:
\begin{align*}
A(x) &= -x^3|x| + 1.1 x^3 - 0.016x \\
\tilde A(x) &= (-0.58 \pm 0.06) x^3|x| + (0.9 \pm 0.2) x|x| +(-0.2 \pm 0.2) x
\end{align*}
\begin{align*}
B^2(x) &= 0.032 x^2 + 1\times10^{-5} \\
\tilde B^2(x) &= (0.028 \pm 0.009) x^2 + (0.003431 \pm 0.009)
\end{align*}
The $R^2$-score for the prediction vs true ($\tilde x=x$) was $R^2=-11$.
The $R^2$-score for the scaled prediction vs true ($-0.6\tilde x=x$)was $R^2=-0.06$.

High correlation ($\epsilon_1=0.5$) shown in Fig. \ref{fig:higher_Correlation_moments}:
\begin{align*}
A(x) &= -x^3|x| + 1.1x^3 - 0.016x \\
\tilde A(x) &= (-0.5 \pm 0.2) x^5 + (0.5 \pm 0.4) x^3|x| + (0.05 \pm 0.2) x|x|
\end{align*}
\begin{align*}
B^2(x) &= 0.5 x^2 + 1\times10^{-5} \\
\tilde B^2(x) &= (0.50 \pm 0.01) x^2 + (4.4 \pm 0.1)\times10^{-5}
\end{align*}
The $R^2$-score for the prediction vs true ($\tilde x=x$) was $R^2=0.43$.
The $R^2$-score for the scaled prediction vs true ($0.59\tilde x=x$)was $R^2=0.80$.

\section{Lattice Boltzmann data} \label{app:LB_data}
\subsection{Lower Shear-rate case}

\begin{figure}
    \centering
    \includegraphics[width=0.3\linewidth]{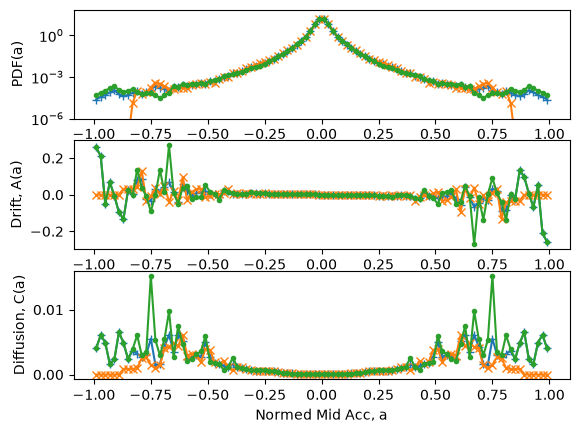}
    \includegraphics[width=0.3\linewidth]{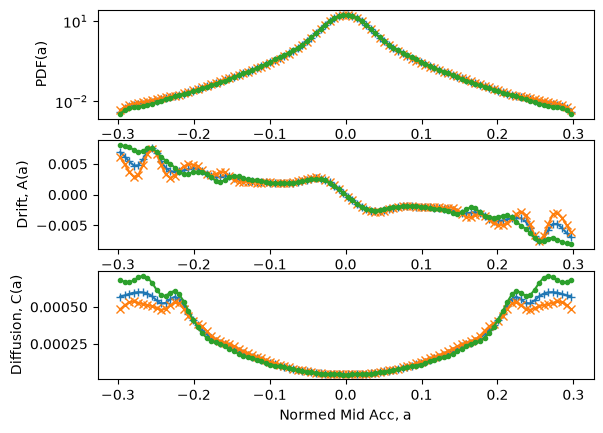}
    \caption{Left: PDF and moments calculated for with the full range of data. Right: PDF and moments calculated for the reduced range of $a \pm 0.3$.
    In both cases the full dataset is shown in blue, the first half of the dataset in orange, and the second half in green.}
    \label{fig:stationary_LB_0.00125}
\end{figure}
\begin{figure}
    \centering
    \includegraphics[width=0.3\linewidth]{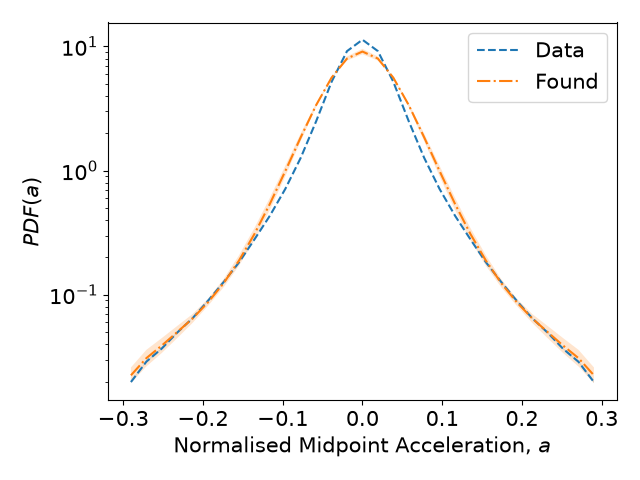}
    \includegraphics[width=0.3\linewidth]{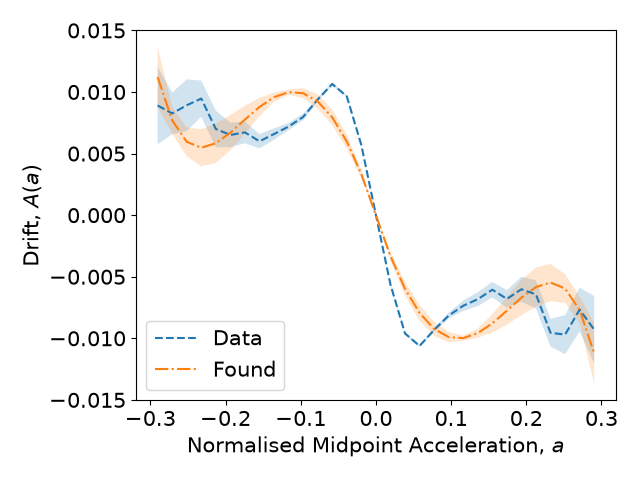}
    \caption{Left: PDF and moments calculated for with the full range of data. Right: PDF and moments calculated for the reduced range of $a \pm 0.3$.
    In both cases the full dataset is shown in blue, the first half of the dataset in orange, and the second half in green.}
    \label{appfig:stationary_LB_0.00125_3-terms}
\end{figure}
Fig. \ref{fig:stationary_LB_0.00125} shows the PDF and moments for the midpoint acceleration data from the Lattice Boltzmann (LB) simulations.
The PDF appears to be stationary in the range $|a| \lesssim 0.5$, but the moments are still not converged in this range.
Reducing the analysis range to be $|a| < 0.3$ gives a stationary PDF with reasonably well converged moments.
There is still small variation present in the moments in the range $0.2 < |a| < 0.3$.

The recovered equations with errors for the low shear case were:
\begin{align}
    \tilde A_{2}(a) &= (-0.042 \pm 0.003) a + (0.10 \pm 0.2) a|a|,\\
    \tilde A_{3}(a) &= (-0.05 \pm 0.01) a + (0.2\pm0.1) a|a| + (-4 \pm 5) a^5,\\
    \tilde B^2(a)   &= (8.55\pm0.08)\times10^{-5} + (0.0159\pm0.004)a^2,
\end{align}
where the errors are calculated through the bootstrapping mentioned previously, and the subscripts on the drift denote the two-term and three-term solutions respectively.

\subsection{Higher Shear-rate case}
\begin{figure}
    \centering
    \includegraphics[width=0.3\linewidth]{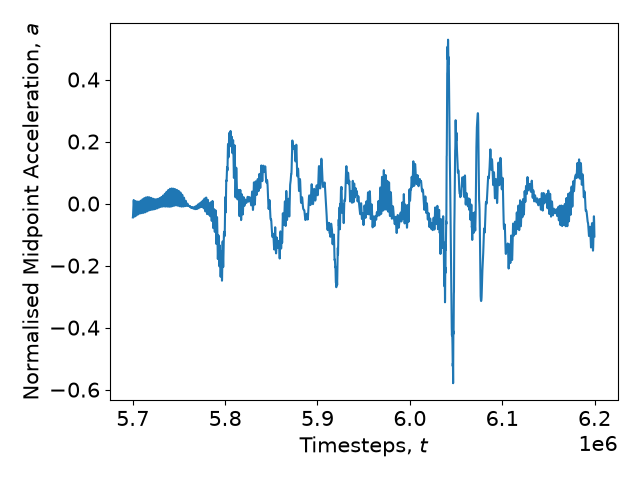}
    \includegraphics[width=0.3\linewidth]{LB_du0.002/pdf_logdu0.002_dr3_di-2_kmcerr_founderr.png}\\
    \includegraphics[width=0.3\linewidth]{LB_du0.002/moment1du0.002_dr3_di-2_kmcerr_founderr.png}
    \includegraphics[width=0.3\linewidth]{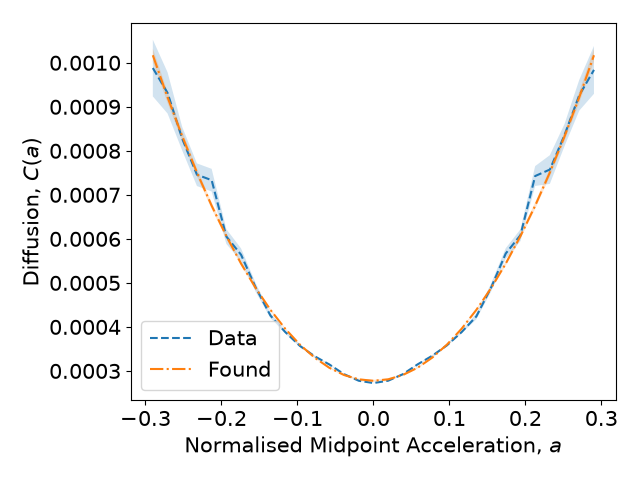}
    \caption{Top left: Normalised midpoint acceleration, $a$, of the LB system as a function of time.  
    Probability distribution (Top right), drift (Bottom left), and diffusion (Bottom right) for the acceleration data (blue dashed) overlaid with fitted equations from the proposed method (orange dot-dashed).
    Uncertainty for the data and fitted functions are given as shaded regions, calculated via bootstrapping.}
    \label{appfig:LB_acceleration_du0.002}
\end{figure}

Section. \ref{sec:LBA} deals with a shear-rate of $du = 0.00125$.
In this section of the Appendix we present the same processing but for a higher shear-rate of $du=0.002$.
\begin{align*}
    \tilde A_2(a) &= (-0.128 \pm 0.005) a + (0.39 \pm 0.03) a|a| \\
    \tilde A_3(a) &= (-0.19 \pm 0.02) a + (0.9 \pm 0.2) a|a| + (-16 \pm 6) a^5  \\
    \tilde B^2(a) &= (5.55 \pm 0.04)\times10^{-4} + (0.0176 \pm 0.0004) a^2
\end{align*}
Which have the same terms as in the lower shear-rate case, but larger coefficients.
Normalisation in both cases is similar ($1.23\times10^{-7}$, $1.14\times10^{-7}$ respectively, ratio: $1.08$) so the difference in coefficients is most likely due to the increase in $du$.


\end{document}